\documentclass[aps,pra,twocolumn,10pt,showpacs,superscriptaddress,floatfix,nofootinbib]{revtex4-2}
\usepackage[utf8]{inputenc}
\usepackage[T1]{fontenc}
\usepackage[english]{babel}
\usepackage{amsmath, amssymb, amsthm}
\usepackage{listings}
\usepackage{xcolor}
\usepackage{graphicx}
\usepackage{mathtools}
\usepackage{csquotes}
\usepackage{fancyhdr}
\usepackage{algorithm}
\usepackage{algpseudocode}
\usepackage{parskip}
\usepackage{enumitem}
\setlist[itemize]{leftmargin=*, nosep}
\setlist[enumerate]{leftmargin=*, nosep}
\usepackage{booktabs}
\usepackage{float}
\usepackage{adjustbox}
\graphicspath{{images/}}
\usepackage{array}
\usepackage[hidelinks]{hyperref}

\lstdefinestyle{matlab}{
  language=Matlab,
  basicstyle=\ttfamily\footnotesize,
  keywordstyle=\color{blue},
  commentstyle=\color{green!40!black},
  stringstyle=\color{red},
  numbers=left,
  numberstyle=\tiny,
  stepnumber=1,
  numbersep=5pt,
  backgroundcolor=\color{gray!10},
  frame=single,
  tabsize=2,
  captionpos=b,
  breaklines=true
}

\counterwithin*{paragraph}{subsection}
\makeatletter
\renewcommand{\p@paragraph}{\p@subsection\thesubsection.}

\makeatother

\newtheorem{example}{Example}
\newtheorem{note}{Remark}
\newtheorem{theorem}{Proposition}

\newtheorem{definition}{Definition}
\DeclareMathOperator{\perm}{perm}
\DeclareMathOperator{\sign}{sign}

\begin{document}

\title{Ising Hamiltonian calculus: \texorpdfstring{\\}{}A general approach to discrete and mixed-variable optimization}

\author{Alexander~M.~Semenov}
\affiliation{Russian Quantum Center, Skolkovo, Moscow 121205, Russia}
\affiliation{Cloud Quantum Technologies, Moscow 121205, Russia}

\author{Sergey~R.~Usmanov}
\affiliation{Russian Quantum Center, Skolkovo, Moscow 121205, Russia}
\affiliation{Cloud Quantum Technologies, Moscow 121205, Russia}

\author{Nadezhda~A.~Lutovinova}
\affiliation{Cloud Quantum Technologies, Moscow 121205, Russia}

\author{Evgeniy~O.~Kiktenko}
\affiliation{Russian Quantum Center, Skolkovo, Moscow 121205, Russia}

\author{Aleksey~K.~Fedorov}
\affiliation{Russian Quantum Center, Skolkovo, Moscow 121205, Russia}
\affiliation{Gazprombank, Moscow 117420, Russia}

\begin{abstract}
An application-oriented formalism (Ising Hamiltonian calculus) is developed based on the Walsh--Fourier representation of pseudo-Boolean functions for the compositional construction of sparse polynomial Ising models for mixed-variable optimization.
The suggested formalism provides a unified representation of variables with finite value sets (binary, integer, real, and complex) and approximation of continuous variables as polynomials in spin variables.
The key tool is the discrete Walsh--Hadamard transform, which establishes a one-to-one correspondence between the values of a variable and the coefficients of its spin Hamiltonian.
Basic algebraic operations on Hamiltonians and procedures for evaluating their energy and gradient are defined, which allows Hamiltonians of arbitrary polynomial expressions to be constructed naturally.
Besides the general approach, a new heuristic algorithm for finding the minimum of a Hamiltonian is proposed and tested on the maximum cut problem (Max-Cut).
For problems with continuous variables, an iterative procedure is developed that successively contracts and translates the search region for the optimal solution.
The procedure is illustrated by solving a mixed project selection problem with semi-continuous variables.
The applicability of the method is demonstrated by synthesizing a \(5\times5\) unitary matrix for Bell-state generation in a linear-optical scheme with postselection: 
After projection onto the nearest unitary matrix, a fidelity of \(F\approx 0.999955\) is achieved at a success probability of \(P\approx 0.111067\), close to \(1/9\) for the class of static five-mode schemes with one measured mode considered here.
The proposed formalism paves the way towards for representing and solving mixed-variable optimization problems.
\end{abstract}

\maketitle


\section{Introduction}

Various real-world problems require the simultaneous optimization of variables that take values both in finite sets and in continuous intervals. 
Scheduling combines the discrete choice of an operation sequence with the start times of operations~\cite{Pinedo2016}; 
in logistics and facility location, the (binary) decision to build a warehouse takes into account shipment volumes and the coordinates of transportation hubs~\cite{Daskin2013}; 
in electrical circuit design, nominal resistance or capacitance values are selected from standard discrete series, whereas currents and voltages vary continuously~\cite{Williams1999}. 
In quantum optics, selecting phases from a discrete set is often accompanied by tuning the continuous transmittances of beam splitters~\cite{PeggBarnett1988,SychLeuchs2010}.
For this reason, many applied problems are mixed and require methods capable of treating discrete and continuous quantities within a unified framework. 

In the continuous relaxation, the discrete nature of some variables is temporarily ignored: the variables are treated as continuous and subsequently rounded. 
Another approach uses specialized algorithms for particular problem classes. 
Continuous relaxation followed by rounding often leads to infeasible solutions or solutions far from optimal, particularly in problems with strong nonconvexity and polynomial constraints. 
Powerful SDP/SOS relaxations are available for polynomial optimization, including problems with discrete and complex variables~\cite{Lasserre2001,Parrilo2003,Josz2018},
but the size of the corresponding relaxations can grow rapidly with the number of variables and the polynomial degree. 
Other methods---mixed-integer linear and nonlinear programming (MILP/MINLP)~\cite{NemhauserWolsey1988,BertsimasWeismantel2005}, 
constraint programming, and metaheuristics---also require models that account for the structure of the variables and constraints of the particular problem.
Improving the computational efficiency of solvers for mixed polynomial optimization remains an important task.

In recent years, substantial progress has been made in solving combinatorial problems by reformulating them as quadratic binary models (Ising/QUBO)~\cite{Lucas2014, Kochenberger2014, GloverKochenbergerDu2019, Semenov2024}
and subsequently applying quantum or quantum-inspired platforms: coherent Ising machines, simulated bifurcation, and systems of coupled oscillators~\cite{Wang2013, Goto2019, Goto2021, Mohseni2022, Tiunov19, Leleu2019}. 
However, many practically important objective functions naturally arise as high-degree polynomials: problems involving many-body interactions, products of amplitudes in quantum optics, and moments of distributions. 
Reducing such polynomials to QUBO ---quadratization--- may require introducing auxiliary variables, increase the problem dimension, and change the landscape of the problem Hamiltonian.

The desire to avoid quadratization has motivated the development of higher-order models, so-called Higher-order Unconstrained Binary Optimization (HUBO), 
and corresponding hardware or algorithmic solvers capable of directly handling polynomial functions of spins~\cite{Bybee2023}.
For example, HUBO problems can be addressed using algorithms inspired by optical coherent Ising machines~\cite{Chermoshentsev2021} or quantum algorithms employing a Grover mixer~\cite{Kiktenko2026}.
Working with complex variables and continuous parameters requires coordinating the spin representation, algebraic operations, gradient evaluation, and iterative solution refinement procedures.

In this work, we propose a closed, application-oriented formalism--- \textit{Ising Hamiltonian calculus}. 
An Ising Hamiltonian is a multilinear polynomial of the following form:
\begin{equation}
H(s)=\sum_{k=0}^n\sum_{i_1<i_2<\ldots <i_k}c_{i_1,i_2,\ldots, i_k}\;s_{i_1}s_{i_2}\ldots s_{i_k},
\end{equation}
where $s=(s_1,\ldots,s_m)$ is an $m$-dimensional vector of spins $s_i\in \{-1,1\}$, $n\leq m$ is the degree of the polynomial, and $c_{i_1,i_2,\ldots, i_k}$ are real coefficients.
The formalism provides a unified description of discrete variables of any type (binary, integer, real, and complex) as sparse multilinear polynomials in spin variables. 
The key tool is the discrete Walsh--Hadamard transform~\cite{Hadamard1893, Walsh1923, Beauchamp1975}, 
which establishes a one-to-one correspondence between the values of a variable and the coefficients of its spin Hamiltonian. 
This viewpoint can be traced back to the pseudo-Boolean optimization of Hammer and Rudeanu~\cite{HammerRudeanu1968,HammerRudeanu1969} and the systematic analysis of Boolean functions~\cite{ODonnell2014}. 
Hamiltonian representations of functions and rules for their composition are also considered in Ref.~\cite{Hadfield2021}. 

In the present work, these tools are combined to handle complex variables using a computationally convenient storage format for Hamiltonians with algebraic operations (addition, multiplication, conjugation, and variable substitution).
The proposed formalism naturally handles polynomials of arbitrary degree. 
To minimize such spin polynomials, we have developed a heuristic algorithm, the Normalized Sign-Gradient Ising Annealer (NSGIA), and, for mixed problems, 
an iterative procedure that contracts and translates the search region, reducing continuous polynomial optimization to a sequence of discrete problems of fixed dimension.
We use NSGIA to illustrate how the proposed formalism can be applied in practice.
The algorithm is demonstrated on two classes of problems: 
maximum cuts in Gset graphs (the best known value is attained for 20 out of 21 graphs in 250 runs) and the synthesis of a \(5\times5\) unitary matrix for Bell-state generation in a linear-optical scheme \cite{Krenn2021,Fldzhyan2023,RuizGonzalez2026}, 
where, after projection onto the nearest unitary matrix, a fidelity of \(F \approx 0.999955\) is obtained at a success probability of \(P\approx 0.111067\), close to \(1/9\), 
achieved in the recently proposed static five-mode scheme with one measured mode~\cite{Fldzhyan2021}.
To the best of our knowledge, the inverse problem of synthesizing a linear-optical scheme with complex amplitudes and target Fock states has not previously been solved using Ising spin Hamiltonians. 
A direct reduction to QUBO would require quadratization of high-degree polynomials by introducing auxiliary variables. 
The proposed formalism allows spin optimization to be applied directly to this class of inverse problems without prior quadratization.

The paper is organized as follows.
In Sec.~\ref{sec2}, we describe the representation of variables as spin Hamiltonians, their storage format, and the basic algebraic operations on them.
In Sec.~\ref{sec3}, we present algorithms for evaluating energy and gradient, as well as the heuristic NSGIA algorithm for finding the minimum of a Hamiltonian.
In Sec.~\ref{sec4}, we describe an iterative process for refining the values of continuous problem variables and illustrate its operation using a mixed project selection problem with semi-continuous variables, 
and apply it to the synthesis of a unitary matrix for Bell-state generation.
We summarize our results and conclude in Sec.~\ref{sec5}.

\section{Variable representation and the algebra of Hamiltonians}\label{sec2}

The central element of the proposed formalism is the representation of a variable with a finite set of values as a multilinear polynomial in spin variables $s_k\in\{-1,1\}$. 
This section introduces the corresponding mathematical framework.

\subsection{Computing the monomial coefficients of a variable Hamiltonian}

Let $V^m$ denote the vector space of all functions \mbox{$f:\{-1,1\}^m \to \mathbb{R}$}, and write $s=(s_1,\ldots,s_m)$ for a spin configuration. 
Every function in $V^m$ has a unique multilinear polynomial representation on the spin cube. There are two natural bases in this space.

\begin{definition}[Standard monomial basis]\label{DMB}
For each $k = 1,\ldots,M$ ($M = 2^m$), define the monomial
{\small
\begin{equation}\label{Sk}
S_k(s) = \prod_{p=1}^m s_p^{b_p},
\end{equation}
}where $b_p \in \{0,1\}$ are the bits in the binary representation of
$k-1 = (b_1 b_2 \ldots b_m)_2$.
The set $\{S_k\}_{k=1}^M$ forms a basis of the space $V^m$.
\end{definition}
\begin{definition}[Indicator polynomial basis]\label{DIB}
For each $k = 1,\ldots,M$, define the indicator polynomial
{\small
\begin{equation}
P_k(s) =\frac{1}{M} \prod_{p=1}^m \left(1 + (-1)^{b_p} s_p\right),
\end{equation}
}
where $b_p$ are the same bits as in Definition~\ref{DMB}.
The polynomial $P_k$ has the indicator property: $P_k(s) = 1$ at the point $s = ((-1)^{b_1}, \ldots, (-1)^{b_m})$, and $P_k(s) = 0$ at all other points. The set $\{P_k\}_{k=1}^M$ forms a basis of the space $V^m$.
\end{definition}

\begin{note} \small
Both bases use the same indexing $k(b)$, determined by the bit combination
$b=(b_1,\ldots,b_m)$ according to
\begin{equation}\label{eqnumw}
k(b) = b_1 2^{m-1} + \ldots + b_{m-1} 2 + b_m + 1.
\end{equation}
\end{note}
An arbitrary function $f(s) \in V^m$ has a unique representation in each basis:
{\small
\begin{equation}\label{eqca}
f(s) = \sum_{j=1}^M c_j(f) S_j(s) = \sum_{k=1}^M x_k(f) P_k(s),
\end{equation}
}where $c(f) = (c_1(f), \ldots, c_M(f))$ and $x(f) = (x_1(f), \ldots, x_M(f))$ are the
coefficient vectors of the expansions in the respective bases.
Eq.~\eqref{eqca} establishes a linear relationship between the values of a variable and the monomial coefficients of its Hamiltonian. 
The change-of-basis matrix allows the monomial coefficients $c(f)$ to be computed from the given vector of values $x(f)$ of the function $f$.

\begin{definition}[Change-of-basis matrix]\label{DHm}

The change-of-basis matrix from the basis $\{P_k\}$ to the basis $\{S_j\}$ is the real $M \times M$ matrix $\mathsf{H}_m = \left (\mathsf{h}_{kj}^m\right )$ whose entries are defined by
\begin{equation}
\mathsf{h}_{kj}^m = c_j(P_k),
\end{equation}
where $c_j(P_k)$ is the coefficient of the monomial $S_j$ in the expansion of the indicator polynomial $P_k$.
\end{definition}

\begin{theorem}[Properties of the change-of-basis matrix]\label{sec2:prop1}
The matrix \(\mathsf{H}_m = (\mathsf{h}_{kj}^m)_{M\times M}\), which defines the change from the basis \(\{P_k\}\) to \(\{S_j\}\), 
is $1/M$ times the Sylvester Hadamard matrix of order $M=2^m$.
It has the following properties:
\begin{enumerate}
  \item Its entries are \(\mathsf{h}_{kj}^m = \frac{1}{M}(-1)^{\sum_{p=1}^m k_p j_p}\), where \(k_p,j_p\in\{0,1\}\) are the bits of \(k-1\) and \(j-1\);
  \item \(\mathsf{H}_m = \frac{1}{M} \mathsf{H}^{\otimes m}\), where \(\mathsf{H} = \begin{pmatrix}1 & 1 \\ 1 & -1\end{pmatrix}\) and \(\otimes m\) denotes the $m$th Kronecker power;
  \item Its inverse is \(\mathsf{H}_m^{-1} = M \mathsf{H}_m\).
\end{enumerate}
\end{theorem}
\begin{proof}[Proof]
See Appendix~\ref{app:proofs}.
\end{proof}

The properties of $\mathsf{H}_m$ yield a simple formula for computing the coefficients of a variable Hamiltonian from a given vector of values of the variable.

\begin{theorem}[]\label{sec2:prop2}
For any function $f(s) \in V^m$, the coefficient vectors in the bases $\{S_j\}$ and $\{P_k\}$
are related by
\begin{equation}\label{eqft}
c(f) = x(f) \mathsf{H}_m, \qquad
x(f) = M c(f) \mathsf{H}_m.
\end{equation}
\end{theorem}
\begin{proof}[Proof]
See Appendix~\ref{app:proofs}.
\end{proof}
\begin{note} \small
The formulas in \eqref{eqft} constitute the Walsh--Hadamard transform, a real-valued analogue of the discrete Fourier transform \cite{ODonnell2014}.
The coefficients $x(f)$ are the values of the polynomial at the vertices of the hypercube $\{-1,1\}^m $,
whereas $c(f)$ is its ``frequency'' spectrum in the monomial basis $\{S_j\}$ (parity functions).
\end{note}

\subsection{Format of the Hamiltonians of problem variables}

When discretizing a problem, each variable (complex, real, integer, or binary) is specified by its own ordered set of values whose cardinality is a power of two. Each variable is assigned its own subset of spins in the spin vector $s$ of the objective Hamiltonian of the problem under consideration.
We define the format of each variable Hamiltonian as a structure with two fields:
$A$, a Boolean incidence matrix relating the monomials of the variable Hamiltonian to all spin variables $s$, and $c$, the vector of its monomial coefficients.
For the monomial coefficients of the Hamiltonian, we specify a representation tolerance
$\epsilon>0$, determined by the particular problem. If $|c_j|<\epsilon$,
the corresponding monomial is removed from the Hamiltonian. This threshold
filtering is applied both immediately after the discrete
Walsh--Hadamard transform and after each
addition or multiplication of Hamiltonians, after collecting like terms.
For the Hamiltonian $\tilde H$ obtained by removing from $H$
all monomials with $|c_j|<\epsilon$, the maximum deviation from the original Hamiltonian satisfies the uniform bound
$\max_{s}\bigl|H(s)-\tilde H(s)\bigr|\;\le\;\sum_{\,j:\,|c_j|<\epsilon}|c_j|$.
This bound applies to a single filtering step; controlling the total error requires accounting for its propagation through subsequent algebraic operations, including amplification by multiplication.
The threshold $\epsilon$ is chosen with regard to the required accuracy and accumulated error. Threshold filtering is also necessary to eliminate numerical noise. Coefficients of small magnitude arise from the approximate nature of floating-point arithmetic.

The value of a variable Hamiltonian at a spin vector is computed as
{\small
\begin{equation}
H_x(s) = \sum_{j=1}^{T} c_j \prod_{i: A_{ji} = 1} s_i,
\end{equation} 
}The Hamiltonian of a complex variable is specified by a pair of real Hamiltonians,
$H_z(s) = \left (H_{\textrm{real}(z)}(s),\; H_{\textrm{imag}(z)}(s)\right )$.

Consider a variable $x$ whose vector of values is a uniform grid of $M=2^m$ points on the interval $[a,b]$, ordered increasingly. The following proposition holds.

\begin{theorem}\label{sec2:prop3}
For a variable with the vector of values
$x=(x_1,\dots,x_M)$, where
{\small
$x_k = a + (b-a)(k-1)/(M-1),\; k=1,\dots,M$},
the Hamiltonian is
{\small
\begin{equation}\label{HX}
H_x(s)=\frac{a+b}{2}-\frac{b-a}{M-1}\sum_{p=1}^m 2^{m-p-1}s_p.
\end{equation}
}
\end{theorem}
\begin{proof}[Proof]
See Appendix~\ref{app:proofs}.
\end{proof}
For a complex variable $z=(x,y)$ with a uniform rectangular grid of $2^{2m}$
points in the rectangle $[a,b]\times [c,d]$, we obtain a complex linear Hamiltonian
$H_z(s)$ given by
{\small
\begin{multline}
    \left(\frac{a+b}{2}-\frac{b-a}{M-1}\sum_{p=1}^m 2^{m-p-1}s_p,\right.\\
    \left.\frac{c+d}{2}-\frac{d-c}{M-1}\sum_{p=1}^m 2^{m-p-1}s_{p+m}\right).
\end{multline}
The form of the Hamiltonian depends substantially on the ordering chosen for its vector of values (see Example~\ref{ex:QAM}).
}
\begin{example}\label{ex:QAM}
In wireless communications, signal modulation uses specific
mappings from bit patterns to constellation points \cite{ProakisSalehi2008SignalSpace,ForneyWei1989}. As an example, consider the Hamiltonian of Gray-coded $2^{2l}$-QAM modulation, as implemented in the MATLAB Communications Toolbox, and the simplest linear Hamiltonian of $2^{2l}$-QAM modulation.

Consider the case $m=2l=4$. The modulation mappings for Gray coding and linear coding are shown in Table~\ref{tab:qam16_matlab}. Applying Proposition~\ref{sec2:prop2}, we obtain the Hamiltonians of this discrete complex variable:
{\small
\begin{equation}\label{eqqam16}
H_z(s)=(-2s_1-s_1s_2,\; 2s_3+s_3s_4) 
\end{equation}
}for Gray coding, and
{\small
\begin{equation}\label{eqqam16l}
H_z(s)=(-2s_1-s_2,\; -2s_3 - s_4) 
\end{equation}
}for linear coding.
For the general case $m=2l$, formulas~\eqref{eqqam16} and \eqref{eqqam16l} take the form
{\small
\begin{equation}\label{eqqam22l}
H_z(s) = 
\left(-\sum_{p=1}^{l} 2^{l-p} \prod_{r=1}^p s_{r},\; 
\sum_{p=1}^{l} 2^{l-p} \prod_{r=1}^p s_{r+l}\right).
\end{equation}
}
and
{\small
\begin{equation}\label{eqqam22ll}
H_z(s) = 
\left(-\sum_{p=1}^{l} 2^{l-p} s_{p},\; 
-\sum_{p=1}^{l} 2^{l-p} s_{p+l}\right).
\end{equation}
}
\begin{table}[t]
\centering
\caption{16-QAM constellation points indexed according to Gray coding and linear coding}
\label{tab:qam16_matlab}
\footnotesize
\setlength{\tabcolsep}{3pt}
\begin{tabular}{|c|c|*{4}{w{r}{0.75cm}|}}
\hline
& & \multicolumn{2}{c|}{Gray coding}
  & \multicolumn{2}{c|}{Linear coding} \\
\cline{3-6}
Index $k$ & $k-1=(b_1b_2b_3b_4)_2$
  & \multicolumn{1}{c|}{$x_k$} & \multicolumn{1}{c|}{$y_k$}
  & \multicolumn{1}{c|}{$x_k$} & \multicolumn{1}{c|}{$y_k$} \\
\hline
1 & 0000 & \(-3\) & \(3\) & \(-3\) & \(-3\) \\ \hline
2 & 0001 & \(-3\) & \(1\) & \(-3\) & \(-1\) \\ \hline
3 & 0010 & \(-3\) & \(-3\) & \(-3\) & \(1\) \\ \hline
4 & 0011 & \(-3\) & \(-1\) & \(-3\) & \(3\) \\ \hline
5 & 0100 & \(-1\) & \(3\) & \(-1\) & \(-3\) \\ \hline
6 & 0101 & \(-1\) & \(1\) & \(-1\) & \(-1\) \\ \hline
7 & 0110 & \(-1\) & \(-3\) & \(-1\) & \(1\) \\ \hline
8 & 0111 & \(-1\) & \(-1\) & \(-1\) & \(3\) \\ \hline
9 & 1000 & \(3\) & \(3\) & \(1\) & \(-3\) \\ \hline
10 & 1001 & \(3\) & \(1\) & \(1\) & \(-1\) \\ \hline
11 & 1010 & \(3\) & \(-3\) & \(1\) & \(1\) \\ \hline
12 & 1011 & \(3\) & \(-1\) & \(1\) & \(3\) \\ \hline
13 & 1100 & \(1\) & \(3\) & \(3\) & \(-3\) \\ \hline
14 & 1101 & \(1\) & \(1\) & \(3\) & \(-1\) \\ \hline
15 & 1110 & \(1\) & \(-3\) & \(3\) & \(1\) \\ \hline
16 & 1111 & \(1\) & \(-1\) & \(3\) & \(3\) \\ \hline
\end{tabular}
\end{table}
\end{example}
\subsection{Operations on Hamiltonians}
\label{subsec:ops}

The proposed variable representation allows algebraic operations to be performed on variables and Hamiltonians to be constructed for real and complex polynomials in the given variables. The basic operations on Ising Hamiltonians are listed below.
 
\textbf{Collecting like terms.}
This operation combines monomials with identical sets of variables and sums their coefficients. It is implemented by lexicographically sorting the rows of $A$ and accumulating the entries of $c$. The operation is performed after algebraic operations. It is computationally expensive when $A$ has a large number of columns. It is therefore desirable to minimize the number of times it is performed when constructing a Hamiltonian.

\textbf{Comparing Hamiltonians.}
After collecting like terms and removing zero coefficients, two Hamiltonians are equal if their incidence matrices coincide up to a row permutation and their monomial coefficients coincide under the same permutation.

\textbf{Multiplication by a real number.}
The coefficient vector of the Hamiltonian is multiplied by the given number.

\textbf{Addition of real Hamiltonians.} This operation concatenates the incidence matrices and coefficient vectors:
{\small$A=[A_1;A_2], \quad c=[c_1;c_2]$}. 
\begin{note} \small
Under pointwise addition and multiplication, the space $V^m$ forms a commutative unital algebra over $\mathbb{R}$, which admits the following equivalent representations:
\begin{equation}
V^m \cong \frac{\mathbb{R}[s_1,\ldots,s_m]}{\langle s_1^2-1,\ldots,s_m^2-1\rangle} \cong \mathbb{R}^{2^m},
\end{equation}
where multiplication in $\mathbb{R}^{2^m}$ is componentwise. The first isomorphism follows from the uniqueness of the multilinear representation, while the second follows from the representation in the indicator basis.
\end{note}
\begin{note} \small
Scalar multiplication and addition of Hamiltonians allow variables $x$ with an arbitrary finite set of values $M=\{m_1,\ldots, m_N\}$ to be modeled by linear Hamiltonians with additional constraints. It suffices to take a linear combination of the elementary spin Hamiltonians $H_{n}(s)=0.5(1-s_n)$ and impose a constraint on their sum:
\begin{equation}
H_x(s)=\sum_{n=1}^Nm_nH_{n}(s), \quad \sum_{n=1}^NH_{n}(s) = 1.
\end{equation}
Variables whose values form a uniform grid with a number of points that is not a power of two can be modeled as a linear combination of Hamiltonians without constraints \cite[p.5]{Lucas2014}. Consider a uniform grid $(0,1,\ldots,K-1)$, where $K$ is not a power of two. Any other finite uniform grid of $K$ points can be obtained from this grid by scaling and translation. Let $m$ be a positive integer such that $2^m<K<2^{m+1}$. Let $L(s_1,\ldots,s_m)$ be the linear Hamiltonian constructed from the vector of values $(0,1,\ldots,2^m-1)$. Introduce an auxiliary spin $s_{m+1}$.
Then the set of values of the Hamiltonian
\begin{equation}
H(s)=L(s_1,\ldots,s_m)+0.5(K-2^m)(1-s_{m+1})
\end{equation}
coincides exactly with the set of points of the uniform grid under consideration.
\end{note}
\textbf{Multiplication of real Hamiltonians.}
Spin variables satisfy $s_i^2 = 1$; hence, the product of two monomials is a monomial whose variable indices form the symmetric difference (xor) of the index sets of the two monomials. The product of Hamiltonians $H_1$ and $H_2$ is obtained by summing all pairwise products of their monomials:
\begin{equation}
\textrm{xor}\left (A_1(p,:), A_2(q,:)\right ),\quad c_1(p) \cdot c_2(q).
\end{equation}
\begin{note}\small
Many practical problem formulations require semi-continuous variables, whose values are either zero or belong to an interval $[a,b]$ with positive endpoints. Examples include securities portfolio optimization, production scheduling, facility location, and many other problems \cite{Bussieck2003MINLPLib}. These are mixed-variable optimization problems, since such variables must be represented as products $w=yx$, where $y$ is a Boolean variable and $x$ takes values in the interval $[a,b]$. After discretizing the continuous variable, the Hamiltonian of the semi-continuous variable is written as the product $H_w(s)=0.5(1-s_{m+1})H_x(s_1,\ldots,s_m)$.

\end{note}
\textbf{Variable substitution.}
In message encoding for modern communication systems \cite{Richardson2008}, the information bit vector $b^{\text{info}}$ is related to the
codeword $b^{\text{c}}$ by $b^{\text{c}}=G^Tb^{\text{info}} \pmod 2$, where $G$ is the Boolean generator matrix of the code. Converting bit variables to spin variables yields the following substitution:
{\small
\begin{equation}
s_j^{\text{c}}(s^{\text{info}}) = \prod_{i \in G(j)} s_i^{\text{info}},
\end{equation}
}
where $G(j) = \{i: g_{ij} = 1\}$ is the set of indices of the nonzero entries in the $j$th column of the generator matrix $G$. When the Hamiltonian $H(s^{\text{c}})$ is expressed in terms of the information spins $s^{\text{info}}$, its coefficient vector remains unchanged until like terms are collected, while its incidence matrix is transformed according to
$A^{\text{info}}=A^{\text{c}} 
G^T \pmod{2}$. After substitution, distinct monomials may coincide, and their coefficients are summed.

\textbf{Operations on complex Hamiltonians.}
A complex Hamiltonian $Z = (X,Y)$ is represented by a pair of real Hamiltonians, $X$ (the real part) and $Y$ (the imaginary part). All operations on complex Hamiltonians reduce to real operations according to the rules of complex arithmetic:
\begin{itemize}
\item Conjugation: {\small$\overline{Z}=(X,-Y)$}.
\item Multiplication by a complex number:
{\small
\begin{equation}
cZ=(a,b)(X,Y)=\left (aX-bY,\;bX+aY\right).
\end{equation}
}
\item Addition: {\small$Z_1 +Z_2 = (X_1+X_2,\;Y_1+ Y_2)$.}
\item Multiplication of complex Hamiltonians:
{\small
\begin{equation}
Z_1 Z_2 = (X_1X_2 - Y_1 Y_2,\;X_1 Y_2 + Y_1 X_2).
\end{equation}
}
\end{itemize}
To illustrate the use of these operations, we construct the Hamiltonian for signal detection in multiple-input multiple-output (MIMO) communication systems.

\begin{example} \small
Signal detection in MIMO communication systems.

Consider the problem of maximum-likelihood (ML) detection in systems with multiple transmit and receive antennas.
Suppose that $N_t$ symbols are transmitted, each selected from a $2^m$-QAM constellation $Q$ with even $m$. A receiver with $N_r$ antennas receives the vector $y = Az + \xi$,
where $A\in\mathbb{C}^{N_r\times N_t}$ is the known channel matrix, $z\in Q^{N_t}$ is the transmitted symbol vector, and
$\xi\sim\mathcal{CN}(0,\sigma^2I)$ is an additive complex white Gaussian noise vector.
The ML detector seeks
\begin{equation}
\hat{z} = \arg\min_{z\in Q^{N_t}} \|y - Az\|^2.
\end{equation}
Each symbol $z_i$ ($i=1,\dots,N_t$) is a discrete complex variable taking values in a finite set.
Within spin Hamiltonian calculus, we model $z_i$ exactly as described in Section~\ref{sec2}, using dedicated spins and the corresponding Hamiltonian $H_{z_i}$.
The form of these Hamiltonians is known for the most commonly used quadrature amplitude modulations (4-QAM, 16-QAM, and 64-QAM); see formula~\eqref{eqqam16} and its generalization to $2^{2l}$-QAM
in~\eqref{eqqam22l}.
The objective function is the squared Euclidean distance
{\small
\begin{multline}
\|y - Az\|^2 = (y - Az)^\dagger (y - Az)= \\  
\sum_{i,j=1}^{N_t}(A^\dagger A)_{ij}\overline{z}_i z_j-2\operatorname{Re}\left(\sum_{j=1}^{N_t}\left (\sum_{i=1}^{N_r}\overline{y}_i a_{ij}\right )z_j\right )+\|y\|^2.
\end{multline}
}The corresponding Hamiltonian $H_{ML}$ is constructed from the variable Hamiltonians $H_{z_i}$ using conjugation, multiplication, and addition.
Table~\ref{tab:MIMO} gives the parameters of the resulting Hamiltonians for a $64\times 64$ MIMO system with 4-, 16-, 64-, and 256-QAM signal modulation. The higher degree of these Hamiltonians results from Gray coding: with a linear representation of the QAM coordinates, the Hamiltonian for uncoded ML detection remains quadratic.
\end{example}

\begin{table}[h]
\footnotesize
\centering
\caption{\footnotesize Parameters of signal detection Hamiltonians for MIMO communication systems. The Hamiltonian coefficient representation tolerance is $\epsilon=10^{-12}$.}
\label{tab:MIMO}
\begin{tabular}{|c|c|c|c|c|}
\toprule
MIMO & $n$& $N_{\rm terms}$ & $nnz(A)$ & $Deg$ \\
\midrule
MIMO $64\times64$, $4$-QAM&$128$ &$8193$& $16256$ & $2$ \\ \hline 
MIMO $64\times64$, $16$-QAM &$256$ &$32641$& $97280$ & $4$\\ \hline
MIMO $64\times64$, $64$-QAM  &$384$ &$73345$& $291584$ & $6$ \\  \hline
MIMO $64\times64$, $256$-QAM &$512$ &$130305$& $647680$ & $8$\\ 
\bottomrule
\end{tabular}
\par\medskip
{\footnotesize Notation: $n$~-- number of spins; $N_{\rm terms}$~-- number of monomials; $nnz(A)$~-- number of nonzero entries in the incidence matrix; $Deg$~-- degree.}
\end{table}
\begin{note}
\small
For any Hamiltonian $H(s)$ whose vector of values $X$ contains no zeros, there exists a unique inverse Hamiltonian $H^{-1}(s)$ such that $H(s)H^{-1}(s)=1$ for all spin vectors $s$. The existence and uniqueness of this Hamiltonian follow from Proposition~\ref{sec2:prop2}; the coefficients of $H^{-1}(s)$ are computed as $c=\left (1/x_1,1/x_2,\ldots,1/x_M\right) \mathsf{H}_m$.
Division of Hamiltonians can be defined through multiplication: $H_1/H_2=H_1 H_2^{-1}$.
Analogously to $H^{-1}$, other functions of a Hamiltonian can be defined:
$H^{-n},\; \sin {H}, \; \cos {H}, \; \log {H}, \; \exp {H}$,
provided that the corresponding element-wise operations are defined.
The use of functions of Hamiltonians in optimization is severely limited by the following observations. For a randomly chosen vector of values of length $2^m$, the Hamiltonian coefficient vector typically contains $2^m$ nonzero values, and the Hamiltonian has degree $m$. Functional transformations of the value vector $X$ also lead to a sharp increase in the number of monomials and in the degree of the Hamiltonian. For example, if $X$ is a uniform grid of $2^{12}$ points on $[-\pi,\pi]$, the Hamiltonian $H(s)$ has 12 monomials and degree 1.
At a monomial coefficient representation tolerance of $\epsilon=10^{-12}$, the number of monomials in
$H^{-1}(s)$ increases sharply to 2048, and its degree increases to 11.
The parameters of Hamiltonians obtained by applying various functions to the values of a linear variable Hamiltonian are given in Table~\ref{tab:Hfun}.

\begin{table}[h]
\footnotesize
\centering
\caption{\footnotesize Parameters of Hamiltonians obtained by applying various functions to a variable's vector of values of length $2^{12}$ on $[-\pi,\pi]$. The Hamiltonian coefficient representation tolerance is $\epsilon=10^{-12}$.}
\label{tab:Hfun}
\begin{tabular}{|c|c|c|c|}
\toprule
$Function$ & $N_{\rm terms}$ & $nnz(A)$ & $Deg$ \\
\midrule
$X$ & $12$& $12$ & $1$ \\ \hline 
$X^2$ & $67$& $132$ & $2$\\ \hline
$X^3$  & $232$& $672$ & $3$ \\  \hline
$X^4$ & $562$& $2112$ & $4$\\ \hline
$X^{-1}$  & $2048$& $12288$ & $11$\\ \hline
$\sin{X}$ & $1314$& $7114$ & $9$ \\ \hline 
$\cos{X}$ & $1314$& $7130$ & $10$\\ \hline
$\exp{X}$  & $3582$& $20277$ & $10$ \\  
\bottomrule
\end{tabular}
\par\medskip
{Notation: $N_{\rm terms}$~-- number of monomials; $nnz(A)$~-- number of nonzero entries in the incidence matrix; $Deg$~-- degree.}
\end{table}
{\small
The direct use of functions in constructing the objective Hamiltonian is also limited by the need to form the Hamiltonian's vector of values, which becomes an insurmountable obstacle for large $m$. One possible solution is to expand the functions in Taylor series and approximate a function of a Hamiltonian by a Taylor polynomial in that Hamiltonian. The addition and multiplication operations defined above suffice for this purpose.}
\end{note}

\section{The NSGIA heuristic algorithm for Hamiltonian minimization}
\label{sec3}
Having established a formalism for constructing spin Hamiltonians of arbitrary
polynomial expressions, we turn to their minimization.
This section presents algorithms for evaluating the energy and gradient of a Hamiltonian, as well as a stochastic sign-gradient heuristic for finding its minimum value.
The proposed format allows the value and gradient of a Hamiltonian to be evaluated efficiently at real-valued or spin arguments. When the energy and gradient are evaluated at real-valued points, the spin variables $s_i$ are assumed to be relaxed to the real line $\mathbb{R}$.

\subsection{Algorithms for evaluating Hamiltonian energy and gradient}

This section presents algorithms for evaluating energy and gradient. A separate fast algorithm is given for evaluating Hamiltonian energy at spin vectors.

\paragraph{Energy evaluation for spin variables.}

For spin variables $s_i \in \{-1, 1\}$, we use the bit representation $b_i=(1-s_i)/2$ and the identity
{\small
\begin{equation} \label{eq:sb}
\prod_{i: A_{ji} = 1} s_i = 1 - 2\Bigl(\sum_{i: A_{ji} = 1} b_i \bmod 2\Bigr). 
\end{equation}
}This identity replaces direct multiplication of signs with integer summation of bits modulo two, which is implemented efficiently using sparse matrix multiplication and element-wise operations on bit arrays. Pseudocode for the algorithm, which evaluates the energies of a batch of $K$ spin configurations in a single pass, is provided in Appendix~\ref{app:algorithms} (Algorithm~\ref{alg:energy}). 

\paragraph{Energy evaluation for real-valued variables.}

For real-valued variables, we use the representation
\(x = s \cdot a\), where \(s = \operatorname{sign}(x)\) is the sign and \(a = |x|\) is the absolute value.
The product of the variables in a monomial then factors as
{\small
\begin{equation}
\prod_{i: A_{ji} = 1} x_i = \Bigl(\prod_{i: A_{ji} = 1} s_i\Bigr) \cdot \Bigl(\prod_{i: A_{ji} = 1} a_i\Bigr).
\end{equation}
}The product of signs is computed using the bit identity~\eqref{eq:sb}. The product of absolute values is replaced by a sum of logarithms:
{\small
\begin{equation}
\prod_{i: A_{ji} = 1} a_i = \exp\Bigl(\sum_{i: A_{ji} = 1} \log a_i\Bigr),
\end{equation}
}This reduces the evaluation of all monomials to a single sparse matrix--vector multiplication involving the logarithms, followed by element-wise exponentiation. Zero coordinates are handled separately: during evaluation, they are temporarily replaced by ones; after the number of zero factors in each term is counted, the corresponding monomials are set to zero (see Appendix~\ref{app:algorithms}, Algorithm~\ref{alg:energy_real}). This approach allows energy to be evaluated efficiently for batches of real-valued configurations without explicitly iterating over all variables in each monomial.

\paragraph{Simultaneous evaluation of gradient and energy.}

To jointly evaluate the energy $E = H(x)$ and gradient $\nabla H(x)$ of the multilinear Hamiltonian $H$ at a real vector $x$, we use the same representation $x = s \odot a$ and the same classification of monomials by the number of zero factors as in the energy evaluation algorithm. Monomials containing at least one zero-valued variable automatically make a zero contribution to the energy after post-processing (see Algorithm~\ref{alg:energy_real}). Their contributions to the gradient, however, are handled differently:
\begin{itemize}
  \item if a monomial contains no zeros, its contribution to the gradient is computed using $\frac{\partial}{\partial x_j} \prod_{i \in M} x_i = \frac{1}{x_j} \prod_{i \in M} x_i$ ($j \in M,\; x_j \neq 0$), i.e., by multiplying the already evaluated monomial by the reciprocal $1/x_j$;
  \item if a monomial contains exactly one zero factor $x_k$, its only nonzero partial derivative is the one with respect to $x_k$, which equals the product of the remaining factors (computed by temporarily replacing $x_k$ with one);
  \item monomials containing two or more zeros do not contribute to the gradient.
\end{itemize}
Full pseudocode, including the details of zero handling, is provided in Appendix~\ref{app:algorithms} (Algorithm~\ref{alg:energy_grad_real}).

\subsection{The NSGIA algorithm}

This section presents NSGIA, a new stochastic sign-gradient heuristic with projection onto the hypercube for solving the problem
{\small
\begin{equation}
    H(s)\to \min, \quad s\in \{-1,1\}^n.
\end{equation}
}
\paragraph{Algorithm description.}
The algorithm relaxes the spin variables $s$ to the box $I^n=[-1,1]^n$. This relaxation preserves the minimum values of multilinear polynomials:
 {\small
\begin{equation}\label{eq:accuracy}
    \underset{x\in I^n}{\min}H(x)=\underset{s\in \{-1,1\}^n}{\min}H(s).
\end{equation}
}To justify~\eqref{eq:accuracy}, note that for any point \(x\in[-1,1]^n\), there exists a spin vector \(s\in\{-1,1\}^n\) such that \(H(s)\le H(x)\).
Indeed, fixing all coordinates except \(x_i\), we see that \(H\) is linear in \(x_i\); the minimum of a linear function on \([-1,1]\) is attained at one of its endpoints.
Replacing \(x_i\) by the corresponding value \(s_i=\pm1\) does not increase \(H\). Repeating this procedure for all coordinates yields the required spin vector \(s\).

To keep the variables $x$ within the box $I^n$, the clipping function $\phi(x_i)=\min (\max(x_i,-1),1)$ is applied componentwise after each iteration of the algorithm.
We assume that the variables depend on time (the iteration index after discretization of the model). The time evolution of the variables $x(t)$ is specified by a system of differential equations
{\small
\begin{equation}\label{eq:fxt}
\dot x=F(x(t),t), \quad x(0)=x^0.
\end{equation}
}The iterative update of the variables is then written as
{\small
\begin{equation}
 x(t+1)=\phi \left ( x(t)+F(x(t),t)\Delta(t)\right),\quad t=0,\ldots,T-1,
\end{equation}
}where {\small$\Delta(t)=\Delta_0\sqrt{n}\big (1-t/T\big )$}. 
The factor $\sqrt{n}$ compensates for the $1/\sqrt{n}$ scaling of the root-mean-square component of a unit vector, so that $\Delta_0$ sets the scale of the update per coordinate.
The initial vector $x^0$ is generated randomly in a neighborhood of zero.
At each iteration, a spin vector $s(t)=\sign_{\pm}(x(t))$ is obtained,
where $\sign_{\pm} (x)=\sign (x),  x\ne 0$ and $\sign_{\pm}(0)=1$.
The spin vector with the lowest energy $H(s(t))$ is selected as the solution. To accelerate convergence of the iterative process, we use the momentum method \cite{Qian1999}.
Our choice of the function $F(x,t)$ governing the dynamics of the iterative process is based on the following heuristic considerations.
In many quantum-inspired algorithms, such as
coherent Ising machines~\cite{Wang2013,Tiunov19,Mohseni2022,Bybee2023},
simulated bifurcation~\cite{Goto2019,Goto2021},
and coupled-oscillator methods~\cite{Leleu2019},
as well as in classical neural-network approaches~\cite{Hopfield1985},
the function $F(x,t)$ contains terms collinear with the gradient of
the spherical constraint $G(x)=\sum_{i=1}^nx_i^2-n=0$. It is natural to consider the Lagrangian $L(x,\lambda)=H(x)+\lambda G(x)$. 
This introduces an additional variable $\lambda$, and, under certain conditions, the dynamics of the extended system can be written as two equations, $\dot x=-\nabla L(x,\lambda)$ and $\dot \lambda=G(x)$ \cite{Masahiro1996,Ercsey2011,Molnar2018,Vadlamani2020}. 
On the other hand,
in a neighborhood of a stationary point of the auxiliary problem with a spherical constraint, 
the magnitude of the Lagrange multiplier can be estimated from the stationarity condition $\nabla L(x,\lambda)=0$ as the ratio of the norms of the gradients of the Hamiltonian and the spherical constraint, $|\lambda |\approx \|\nabla H(x)\|/\|\nabla G(x)\|$. 
This observation motivates the following heuristic normalization of the right-hand side of the equation of motion:
{\small
\begin{equation}\label{eq:move1}
\begin{split}
F_1(x,t)&=-\frac{\nabla H(x)}{\|\nabla H(x)\|}-\frac{\nabla G(x)}{\|\nabla G(x)\|}\\ 
&=-\frac{x}{\|x\|}-\frac{\nabla H(x)}{\|\nabla H(x)\|}.
\end{split}
\end{equation}
}The spherical constraint serves only as a heuristic motivation here and is not maintained by the NSGIA dynamics. For the continuous noiseless dynamics $F_1$, without discretization or projection, and with nonzero $x$ and $\nabla H(x)$, 
the time derivative of the Hamiltonian satisfies the following expression:
{\small
\begin{equation}
\frac{\text{\rm d}H}{\text{\rm d}t}=(\nabla H,F_1)=-\frac{(\nabla H,x)}{\|x\|}-\|\nabla H\|\leq 0.
\end{equation}
}

\begin{figure*}[t]
\centering
\includegraphics[width=1\textwidth]{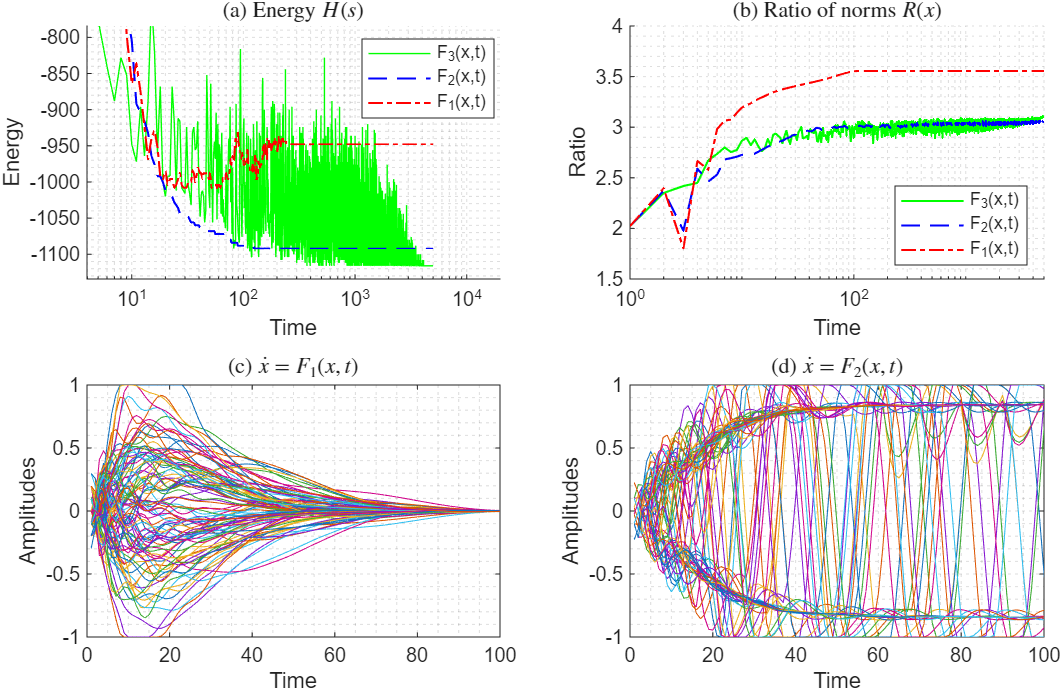}
\caption{\small Evolution of the Ising Hamiltonian energy for three variants of the equation of motion. The functions $F_1(x,t), F_2(x,t)$, and $F_3(x,t)$ are defined by~\eqref{eq:move1}, \eqref{eq:move2}, and \eqref{eq:move3}, respectively; \footnotesize $R(x)=\|\nabla H(x)\|/\|x\|$. The Hamiltonian $H(s)$ is constructed for the Max-Cut problem of partitioning the vertices of a graph into two sets so as to maximize the sum of the weights of edges between them. For a graph $G = (V,E)$ with weights $w_{ij}$, the corresponding Hamiltonian is $H(s) = \sum_{(i,j ) \in E } w_{ij} s_is_j$. Graph $G$ is instance $12$ from the Stanford Gset collection \cite{Gset}.}
\label{figNSGIA}
\end{figure*}

Figure~\ref{figNSGIA}(a) shows the evolution of the Hamiltonian energy for graph $G$ (instance G12 from the Stanford Gset collection) over the iterations of the algorithm with the equation of motion defined by~\eqref{eq:move1}. Figure~\ref{figNSGIA}(c) shows the corresponding amplitudes $x_i(t)$, which decay toward zero after an initial transient. This behavior is consistent with the nonpositive radial velocity of the continuous dynamics governed by $F_1$, $\mathrm{d}\|x\|/\mathrm{d}t=-1-\cos\theta\leq 0$, where $\theta$ is the angle between $x$ and $\nabla H(x)$ when both are nonzero.
Along the trajectory shown on figure~\ref{figNSGIA}(a), the dynamics based on the normalized gradient
leave the low-energy region of the Ising Hamiltonian $H(s), s=\sign(x)$ and stabilize at $H(\hat{s})=-948,\;\hat{s}=-\sign{e}$, where
$e$ is an eigenvector of the weight matrix of graph $G$ corresponding to its smallest eigenvalue, $\lambda_e\approx -3.5561$. The norm ratio $R(\hat{x})$ is then equal to $-\lambda_e$ (see Figure~\ref{figNSGIA}(b)).
Along this eigendirection, the two terms in $F_1$ cancel. 
To allow the dynamics to leave this direction, we propose replacing
the gradient $\nabla H(x)$ by its componentwise sign:
{\small
\begin{equation}\label{eq:move2}
F_2(x,t)=-\frac{x}{\|x\|}-\frac{\sign (\nabla H(x))}{\|\sign (\nabla H(x))\|}.
\end{equation}
}When passing from $F_1(x,t)$ to $F_2(x,t)$, the change in the time derivative $\text{\rm d}H/\text{\rm d}t=(\nabla H,F)$ is nonnegative, as follows from the Cauchy--Schwarz inequality:
{\small
\begin{equation}
\begin{split}
(\nabla H,F_2-F_1) &= -\frac{\sum_{i=1}^n|\partial H/\partial x_i|}{\sqrt{k}} \\
    &\quad {}+ \sqrt{\sum_{i=1}^n\left (\partial H/\partial x_i\right )^2} \geq 0,
\end{split}
\end{equation}
}where $k$ is the number of nonzero coordinates of $\nabla H(x)$.
This nonnegative change in the derivative weakens the monotonic descent of the continuous Hamiltonian $H(x(t))$ and does not by itself guarantee an improvement in the discrete energy $H(\sign_{\pm}(x))$.
The use of the sign alone in stochastic gradient methods has been studied; in particular, convergence guarantees under suitable assumptions have been obtained for nonconvex stochastic optimization, along with substantial compression of the communicated gradient in distributed computing systems \cite{Bernstein2018}.
On the other hand, this replacement makes the right-hand side of the equation
of motion discontinuous on the surfaces $\partial H(x)/\partial x_i = 0$.
According to the theory of differential equations with discontinuous right-hand
sides~\cite{Filippov1960}, such systems may exhibit
situations in which a solution cannot leave a surface of discontinuity once it reaches it, as well as situations in which a periodic solution exists.
The numerical experiment exhibits a mixed regime: some amplitudes quickly
stabilize, whereas for the others the sign of the corresponding derivative continues
to switch near the discontinuity surfaces (see Figure~\ref{figNSGIA}(d)). Along the trajectory shown, these dynamics are accompanied by stabilization of the spin energy in the low-energy region $H(s)<H(\hat{s})$, at an energy level that depends on the randomly chosen initial vector $x^0$ and on the algorithm parameters.
To increase the probability that the energy $H(s)$ stabilizes at a global minimum,
we add random noise orthogonal to the radial direction:
{\small
\begin{equation}\label{eq:move3}
 F_3(x,t)=\frac{-r_1x(t)+r_2\xi(t)}{\|-r_1x(t)+r_2\xi(t)\|}-\frac{\sign\big(\nabla H(x(t))\big )}{\|\sign\big(\nabla H(x(t))\big )\|},   
\end{equation}
}
where $r_1, r_2\overset{\text{iid}}{\sim} \mathcal{U}(0,1)$, and the noise vector $\xi$ is constructed as follows. Let $\zeta \sim \mathcal{N}(0,1)^n$.
We set $\xi$ equal to the projection of $\zeta$ onto the orthogonal complement of $x$,
normalized to have magnitude $\sigma \sqrt{n}$, i.e., $\xi=\sigma \sqrt{n} \zeta_{\mathrm{perp}}/\|\zeta_{\mathrm{perp}}\|$, where $\zeta_{\mathrm{perp}}=\zeta-(x^T\zeta)x/(x^Tx)$ is orthogonal to $x$ and $\sigma \sqrt{n}$ is the noise amplitude.
Figure~\ref{figNSGIA}(a) shows the evolution of the
Hamiltonian energy over the iterations of the algorithm with the equation of motion defined by~\eqref{eq:move3}.
The Hamiltonian energy stabilizes at the best known Ising energy of -1116 for the graph $G$ under consideration.
Pseudocode for NSGIA is given in Appendix~\ref{app:algorithms} (Algorithm~\ref{alg:quantum_solver}). The algorithm returns the lowest energy $E^{\text{best}}$ attained over the iterations and the corresponding spin configuration $s^{\text{best}}$, as well as the results of all iterations, $s(t)$ and $H(s(t))$.

\subsection{NSGIA test results for the max-cut problem}

The algorithm was tested on the Max-Cut problem of partitioning the vertices of a graph into two sets so as to maximize the sum of the weights of edges between them. Graphs G1--G21 were taken from the Stanford Gset collection. The test results are presented in Table~\ref{tab:nsgia_results}. The weights of the resulting cuts are related to the Ising energy by $C(s) = \left ( W - H ( s ) \right )/2 ,\quad
W = \sum_{(i,j) \in E} w_{ij}$.
The same algorithm parameters were used for all graphs: number of iterations $T=15000$, time-step parameter $\Delta_0=3$, noise level $\sigma=3$, and momentum smoothing factor $\alpha=0.5$. Computer specifications: AMD Ryzen 7 7700 processor, 8 cores, 3.8 GHz; 64 GB of RAM.

\begin{table}[t]
\footnotesize
\centering
\caption{\footnotesize NSGIA test results for graphs from the Gset collection (number of runs $K=250$).}
\label{tab:nsgia_results}

\begin{tabular}{c r r r r r}
\toprule
Instance & $\mathrm{med}(C)$ & $C_{\mathrm max}$ &  $C_{\mathrm{best}}$ &  $N_{\mathrm{succ}}$ & $t$, sec. \\
\midrule
G1  & 11588 &  11624 & 11624 & 14 & 3.5196 \\
G2  & 11590 &  11620 & 11620 &3  & 3.5399 \\
G3  & 11591 & 11622  & 11622 &13 & 3.5570 \\
G4  & 11621 & 11646 & 11646 &10  & 3.5428 \\
G5  & 11606 & 11631 & 11631 &7  & 3.4983 \\
G6  & 2150 & 2178 & 2178 &10 & 3.4882 \\
G7  & 1984 &  2006  & 2006 &7 & 3.5215 \\
G8  & 1987 & 2005  & 2005 &10 & 3.2628 \\
G9  & 2028 &  2054 & 2054 &5  & 3.3263 \\
G10 & 1975 &  2000 & 2000 &4  & 3.4859 \\
G11 & 558 &  564  & 564 & 6  & 0.78204 \\
G12 & 552 &  556  & 556  &9  & 0.77600 \\
G13 & 576 &  582  & 582 &1  & 0.77915 \\
G14 & 3056 &  3062 & 3064 &0  & 1.2822 \\
G15 & 3045 &  3050 & 3050 &3  & 1.2794 \\
G16 & 3043 & 3052  & 3052 &1  & 1.2700 \\
G17 & 3038 & 3047  & 3047 &1  & 1.3063 \\
G18 & 982 & 992    & 992 &2  & 1.2926 \\
G19 & 898 &  906  & 906 &6  & 1.1913 \\
G20 & 932 & 941  & 941 &30  & 1.2343 \\
G21 & 919 & 931  & 931 &3  & 1.3170 \\
\bottomrule
\end{tabular}
\par\medskip
{\footnotesize Notation: $\mathrm{med(C)}$~-- median cut weight; $C_{\mathrm max}$~-- maximum cut weight found by the algorithm; $C_{\mathrm{best}}$~-- best known cut weight; $N_{\mathrm{succ}}$~-- number of successful runs in which the algorithm attained $C_{\mathrm{best}}$; $t$~-- mean time per algorithm run in seconds.}
\end{table}
For all graphs except $G14$, the algorithm attained the best known value $C_{\mathrm{best}}$ (see, for example, \cite{QuicoptGSET}) in 250 runs; for G14, it attained this value in 1000 runs. The results in the table were obtained using one common set of NSGIA parameters for all graphs, without per-instance tuning. The results for each graph depend substantially on the parameter settings. For example, with $\alpha=0.4$ and all other parameters unchanged, there were $58$ successful runs for G6 and $81$ for G20, out of $250$ runs in each case.

\section{An iterative algorithm for continuous and mixed-variable problems and its applications}

\label{sec4}

The methods described above solve unconstrained discrete optimization problems.
For problems with mixed variables, we propose an iterative
procedure that contracts and translates the search region to approximate
continuous solutions.
Consider a polynomial optimization problem of the form $P_0(x)\to \min$, subject to $P_j(x)=0,\;j=1,\ldots,l$ and $x\in D=[a_1,b_1]\times\ldots\times [a_p,b_p]$. Here, the objective function and constraints are real-valued polynomials. An inequality constraint $P_j(x)\leq 0$ can be converted to the equality $P_j(x)+y=0$ by introducing an additional nonnegative variable $y\in [0,b_j]$, where $b_j\geq -\underset{D}{\min}\;P_j(x)$.
We assume that the problem under consideration has a solution $\hat{x}$.

\subsection{An iterative algorithm for finding continuous solutions}
\paragraph{Problem discretization.}
The initial search region is the $p$-dimensional box $I^0=[a_1,b_1]\times\ldots\times [a_p,b_p]$.
For each variable, a uniform grid of $M=2^m$ points is defined on the corresponding interval. The grid points, ordered increasingly, form the vector of values of the variable Hamiltonian. Formula~\eqref{HX} gives the linear Hamiltonian of the variable, $X_i^{(0)}(s),i=1,\ldots,p$. Each variable depends on its own $m$ dedicated spin variables, and $s$ is the combined spin vector of all variables, of dimension $mp$.
An important property of these Hamiltonians is that the coefficient of the constant monomial is exactly the center of the interval, $(a_i+b_i)/2$.
We take $x^{(0)}=(a+b)/2$ as the initial approximation to the solution. Let $r^{(0)} = (b-a)/2$ denote the vector of initial variable scales.
Using the operations in Section~\ref{subsec:ops}, the current variable Hamiltonians
$X_i^{(0)}$ are used to construct the objective Hamiltonian $H_0^{(0)}(s)$ and the constraint Hamiltonians $H_j^{(0)}(s), j=1,\ldots,l$.
The objective and constraint Hamiltonians are combined into a single problem Hamiltonian by adding penalty terms to the objective Hamiltonian:
\begin{equation}\label{eq:Hcon}
 H_{\text{problem}}^{(0)}(s)=H_0^{(0)}(s)+\sum_{j=1}^l\lambda_j \left (H_j^{(0)}(s)\right )^2,   
\end{equation} 
where $\lambda_j > 0$ are penalty coefficients.
If there exist spin vectors $s$ at which all constraints vanish simultaneously,
then, because the objective function and constraints take only finitely many values, there exist penalty coefficients for which minimizing the combined Hamiltonian~\eqref{eq:Hcon} is equivalent to minimizing the objective Hamiltonian $H_0^{(0)}(s)$ subject to $H_j^{(0)}(s)=0$.
For example, in a problem with a single constraint, a coarse lower bound for the penalty coefficient can be taken as any number greater than the ratio of the difference between the largest and smallest values of $H_0^{(0)}(s)$ to the smallest positive value of the squared constraint function $H_1^{(0)}(s)$.
If the constraints do not vanish simultaneously, solving~\eqref{eq:Hcon} provides only an approximation to the continuous solution $\hat{x}$. Its quality is determined by the resolution of the variable grids, the position of the feasible set of the continuous problem relative to the grids, and the penalty coefficients.

\paragraph{Iterative algorithm.}
The iterative algorithm has four parameters: the contraction factor $q \in (0,1)$ for the intervals of variable values at each iteration, the coefficient representation threshold $\epsilon>0$ for the problem Hamiltonian, the variable discretization scale threshold $r_{\rm min}>0$, and the maximum number of iterations $K_{\rm max}$. The contraction factor $q$ may be shared by all variables or chosen individually.
The iterative process consists of the following steps.
\begin{enumerate}

\item \textbf{Construct the problem Hamiltonian.} Using the operations in Section~\ref{subsec:ops}, construct the Hamiltonian $H_{\text{problem}}^{(k)}(s)$ from the current variable Hamiltonians
$X_i^{(k)}$. Remove monomials whose coefficient magnitudes are below the prescribed threshold $\epsilon$.

\item \textbf{Find an approximate solution.} Minimize the resulting Hamiltonian.
The optimal spin state $s^{opt}$ found gives the vector of values of all variables, $x^{(k)} = \left (x_1^{(k)}, \dots, x_p^{(k)}\right )$, where each component is evaluated from its Hamiltonian:
$x_i^{(k)}=X_i^{(k)}(s^{opt})$.

\item \textbf{Check the stopping criteria.} The algorithm terminates if at least one of the following conditions holds: $\underset{i}{\max}\; r_i^{(k)}<r_{\rm \min}$ or $k=K_{\rm max}$.
The vector $x^{(k)}$ is returned as an approximate solution to the continuous problem.
\item \textbf{Contract and translate the search region.} Construct a new Hamiltonian for each variable as follows. Consider the interval $I_i^{k+1}$ centered at the value $x_i^{(k)}$ found, with the reduced scale $r_i^{(k+1)} = q \cdot r_i^{(k)}$.
If $I_i^{k+1}$ contains points outside $I_i^0$, set $I_i^{k+1}=I_i^{k+1}\cap I_i^0$ and recompute the scale as
$r_i^{(k+1)} = |I_i^{k+1}|/2$.
By linearity of the Walsh--Hadamard transform, converting the initial variable Hamiltonian $X_i^{(0)}$ into the new Hamiltonian $X_i^{(k+1)}$ reduces to two simple operations:
\begin{enumerate}
\item multiply all coefficients of $X_i^{(0)}$ by $|r_i^{k+1}|/|r_i^0|\leq q^{k+1}$;
\item set the coefficient of the constant monomial equal to the center of $I_i^{k+1}$.
\end{enumerate}

\end{enumerate}

\paragraph{Properties of the iterative process.}

The proposed algorithm has the following properties:
\begin{itemize}

\item \emph{Fixed number of spins.}
The number of spins assigned to each variable remains unchanged from one iteration to the next.

\item \emph{Linear complexity of variable Hamiltonian updates.}
Updating the variable Hamiltonians---multiplying the coefficients by a scalar and changing the coefficient of the constant monomial---takes time proportional to the number of monomials and does not require repeating the Walsh--Hadamard transform.

\end{itemize}
The algorithm remains unchanged for mixed problems. In this case, the Hamiltonians of the discrete variables remain constant throughout all iterations.

The iterative algorithm described above does not guarantee that an optimal solution will be found to the specified accuracy. 
The optimal solution may lie outside the search box after it has been translated and contracted. 
One possible way to address this issue is to restart the algorithm with the initial search box centered at the solution obtained in the preceding run. 
Sec.~\ref{subsec43} considers this approach for the synthesis of a unitary matrix for Bell-state generation.
More elaborate rules for changing the scale of the search box based on the optimization results at previous iterations are also possible. 
Such rules depend on the specific problem under consideration.

\subsection{A mixed-variable optimization example: Project selection with adjustable intensity}
\label{sec:mixed_example}

To illustrate the applicability of the proposed formalism to problems with mixed variables, consider a model project selection problem with adjustable intensity. Such problems with semi-continuous variables are common in production and portfolio optimization (see, for example, the MINLPLib library~\cite{MINLPLib}).
\paragraph{Problem formulation.}
There are three projects ($n=3$). Each project $i$ may either remain inactive ($x_i=0$) or be implemented at an intensity $x_i \in [1,5]$. The objective function is
\begin{equation}\label{eq:goal}
f(x) = 2x_1^2 - 6x_1 + 3x_2^2 - 8x_2 + x_3^2 + 2x_3 + x_1 x_2.
\end{equation}
The task is to minimize $f$ subject to $x_i \in \{0\}\cup [1,5]$.
\paragraph{Exact solution.}
To verify the correctness of the model, we compute the global optimum by enumerating all $2^3=8$ combinations of binary variables and analytically solving the quadratic subproblem on the box $[1,5]^k$ (for $k$ active projects). The optimal solution is
$
\hat{x_1} =28/23\approx 1.217391,\;
\hat{x_2} =26/23\approx 1.130435,\;
\hat{x_3} = 0
$,
with objective value $\hat{f} = -188/23\approx -8.173913$.
Note that the third project is not activated ($x_3=0$), illustrating the semi-continuous nature of the variables.

\paragraph{Constructing the problem Hamiltonian.}

Represent $x_i$ as a product $Y_i X_i$, where $X_i\in [1,5]$ is a continuous variable and $Y_i$ is a Boolean variable.
For discretization, an initial vector of values of length $2^m$ is formed for the continuous part of each variable, representing a uniform grid on $[1,5]$. 
We choose $m=2$ for this problem, i.e., two spins are assigned to the continuous part $X_i$ of $x_i$. Let these spins have indices $2i-1,\;2i$. 
For each Boolean part $Y_i$, which determines whether the project is active, a spin with index $2n+i$ is assigned. 
The problem Hamiltonian is therefore a function of the spin vector $s=(s_1,\ldots,s_{3n})$.
Using~\eqref{HX}, we construct the Hamiltonians $H_{X_i}$ of the continuous parts and compute the Hamiltonians of the semi-continuous variables $x_i$ as products of the Hamiltonians of their Boolean and continuous parts: 
\begin{equation}
	H_{x_i}(s) = 0.5(1-s_{2n+i}) \cdot H_{X_i}(s_{2i-1},s_{2i}).
\end{equation}

Substituting $x_i$ into the objective function~\eqref{eq:goal} yields a problem Hamiltonian of degree $4$ with $47$ monomials. 
We then apply the iterative search-region contraction and translation procedure described in Sec.~\ref{sec4}; at each iteration, the discrete problem is solved using NSGIA.

\paragraph{Results.}
The parameters of the iterative procedure and NSGIA are $m=2$, $K_{\rm max}=25$, $q=0.5$, $\epsilon=10^{-12}$, $r_{\rm min}=10^{-8}$, $T=100$, $\Delta_0=3$, $\sigma=3$, and $\alpha=0.5$. 
Table~\ref{tab:mixed_example} gives the variable values at selected iterations.
\begin{table}[h]
\footnotesize
\centering
\caption{Convergence of the iterative procedure for the mixed project selection problem}
\label{tab:mixed_example}
\begin{tabular}{@{}c c c c c c c@{}}
\toprule
Iteration & $x_1$ & $x_2$ & $x_3$ & $Y_1$ & $Y_2$ & $Y_3$ \\
\midrule
1  & 1.000000 & 1.000000 & 0 & 1 & 1 & 0  \\
5  & 1.208333 & 1.125000 & 0 & 1 & 1 & 0  \\
10 & 1.217448 & 1.131510 & 0 & 1 & 1 & 0  \\
15 & 1.217407& 1.130493 & 0 & 1 & 1 & 0  \\
20 & 1.217391 & 1.130433 & 0 & 1 & 1 & 0  \\
25 & 1.217391 &  1.130435 & 0 & 1 & 1 & 0  \\
\bottomrule
\end{tabular}
\par\medskip
{\footnotesize A value of $y_i=1$ indicates that the project is active. 
The third project remains inactive ($y_3=0$) throughout all iterations, while the continuous variables converge to their optimal values.}
\end{table}
The values obtained, $x_1\approx 1.217391$, $x_2\approx 1.130435$, and $x_3=0$, approximate the exact solution to six decimal places. 
This example illustrates the simulating  semi-continuous variables and the operation of the iterative procedure.

\subsection{Synthesis of a unitary matrix for Bell-state generation}
\label{subsec42}

Consider the problem of synthesizing a $5\times5$ unitary matrix $U$
that implements Bell-state generation using
conditional measurement (heralding) in a linear-optical scheme.

\paragraph{Problem formulation.}

The interferometer has $M=5$ spatial modes.
The input consists of $N=4$ indistinguishable photons, one in each of modes
$1$--$4$, while mode $5$ is empty.
We denote the initial Fock state by $|s\rangle = |1,1,1,1,0\rangle$.
After passing through the linear interferometer with unitary matrix $U$, the state becomes a superposition of all possible Fock states with a total photon number of $4$.
At the output, the number of photons in mode $5$ is measured, and events in which exactly $2$ photons are detected in that mode are selected. 
Thus, postselection imposes the condition $t_5=2$.
The remaining $2$ photons are distributed among modes $1$--$4$, giving $10$ possible configurations $t = (t_1,\dots,t_5)$
(the number of ways to distribute $2$ indistinguishable particles among $4$ modes).

The task is to find a unitary matrix $U$ for which the output state observed after postselection is as close as possible to the target Bell state
\begin{equation}
|\psi_{\text{target}}\rangle = \frac{1}{\sqrt{2}}\bigl(|1,0,1,0,2\rangle + |0,1,0,1,2\rangle\bigr).
\end{equation}

Here, the numbers inside the ket denote the photon numbers in modes $1$--$5$,
respectively.
The transition amplitude from the initial Fock state $|s\rangle$
to the final state $|t\rangle$ is given by (see, for example, \cite{Scheel2004})
{\small
\begin{equation}\label{eqCA}
\alpha_{t,s} = 
\frac{\operatorname{perm}(U_{t,s})}{\sqrt{\prod_{i=1}^M t_i! 
\prod_{j=1}^M s_j!}},
\end{equation}
}where $U_{t,s}$ is an $N\times N$ matrix constructed from the entries
of $U$ according to the following rule:
\begin{itemize}
\item for each output mode $i$ with $t_i$ photons, include $t_i$ copies of
the $i$th row;
\item for each input mode $j$ with $s_j$ photons, include $s_j$ copies of
the $j$th column of $U$.
\end{itemize}
In our case, $s=(1,1,1,1,0)$, so $U_{t,s}$ is a $4\times4$ matrix
formed from the first four columns of $U$, with rows
repeated according to $t_i$.

The probability of observing configuration $t$ is
{\small
\begin{equation}\label{eqPt}
P(t) = \bigl|\alpha_{t,s}\bigr|^2 = 
\frac{|\operatorname{perm}(U_{t,s})|^2}{\prod_i t_i! \prod_j s_j!}.
\end{equation}
}To obtain a Bell state after postselection,
the amplitudes of the observed configurations
$t_a=(1,0,1,0,2)$ and $t_b=(0,1,0,1,2)$ must be equal, while those of all other configurations must be zero.
The probability of obtaining the target Bell state is
{\small
\begin{equation}
P_{\text{Bell}}=\frac12 \big|\alpha_{t_a,s}+\alpha_{t_b,s}\big|^2.
\end{equation}
}The probability of successful postselection is
$P = \sum_{t\,:\,t_5=2} P(t)$.
The fidelity of the generated Bell state is
$F = P_{\text{Bell}}/P$.
The goal is to obtain high fidelity $F$ with $P$ as large as possible,
over all unitary matrices $U\in\mathbb{C}^{5\times5}$; the heuristic search used below accepts solutions based on improvement in $F$.

\paragraph{Constructing the problem Hamiltonian.}

For discretization, an initial vector of complex values of length $2^m$ is formed for each variable. 
For this problem, we choose $m=2$, i.e., two spins are assigned to each complex variable $U_{ij}$. 
Let their indices be $k(i,j),\;k(i,j)+1$, where $k(i,j)=10(j-1)+2i-1$. 
The problem Hamiltonian is then a function of the spin vector $s=(s_1,\ldots,s_{n}),\; n=50$.
The initial vector of values for each variable $U_{ij}$ is formed as follows. Let $(\pm 1, \pm 1)$ be the simplest grid in the complex plane, centered at zero. 
Arrange its points as the row vector
{\small
\begin{equation}
G = \left [\left (-1,1\right ),\;\left (-1,-1\right ),\;\left (1,1\right ),\; \left (1,-1\right )\right ].
\end{equation}
}Let $H_G$ be the complex Hamiltonian corresponding to the value vector $G$. Its coefficients are computed using~\eqref{eqft}, applied to the real and imaginary parts of $G$. This gives $H_G=(-s^\prime_1,s^\prime_2)$. Generate a random $5\times 5$ unitary matrix $U^0$.
For the complex variable $U_{ij}$, set the initial value vector to
\begin{equation}
V_{ij}^{(0)} = r^0G+U_{ij}^0I,
\end{equation}
where $r^0>0$ is the initial scale shared by all variables and $I$ is a row vector of four ones. By linearity of the Walsh--Hadamard transform, the variable Hamiltonian is
{\small
\begin{equation}
Z_{ij}^{(0)}(s)= r^0\left(-s_{k(i,j)},\; s_{k(i,j)+1}\right)+U_{ij}^0.
\end{equation}
}At the next iteration, the variable value vectors are transformed according to
{\small
\begin{equation}
V_{ij}^{(k)}=r^0q^{k} G+U_{ij}^{(k-1)}I,
\end{equation}
}where $q<1$ is the contraction factor and $U^{(k-1)}$ is the current accepted solution after iteration $k-1$. If no improvement in $F$ is found, this solution and the center of the search region are retained.
The Hamiltonian of the variable $U_{ij}$ at iteration $k$ is
{\small
\begin{equation}
Z_{ij}^{(k)}(s)= r^0q^{k}\left(-s_{k(i,j)},\; s_{k(i,j)+1}\right)+U_{ij}^{(k-1)}.
\end{equation}
}
The deviation of $U$ from unitarity is measured by the squared Frobenius norm $\bigl\|UU^\dagger - I\bigr\|_F^2$ of $UU^\dagger - I$. The corresponding Hamiltonian is written as
{\small
\begin{equation}
H_{\text{unitary}}^{(k)} = 
\sum_{i,p=1}^5 \Bigl| \sum_{j=1}^5 Z_{ij}^{(k)}\overline{Z_{pj}^{(k)}} - \delta_{ip} \Bigr|^2
\end{equation}
}and is obtained by successively applying addition, multiplication, and conjugation to the complex Hamiltonians $Z_{ij}^{(k)}$.

The probability of obtaining the desired Fock configuration $t$ is determined by the squared modulus of the permanent of the $4\times4$ submatrix $U_{t,s}$. 
For each configuration $t$, the matrix $U_{t,s}$ is constructed according to the photon multiplicities.
The permanent is computed using Ryser's formula \cite{Ryser1963}, which for a $q\times q$ matrix $A$ takes the form
{\small
\begin{equation}
\perm(A) = (-1)^q \sum_{S\subseteq\{1,\dots,q\}} (-1)^{|S|}
    \prod_{i=1}^{q} \Bigl( \sum_{j\in S} A_{ij} \Bigr).
\end{equation}
}
For $q=4$, this is a finite sum ($16$ terms), each term being a product of sums of entries $A_{ij}$. 
Using~\eqref{eqCA} and~\eqref{eqPt}, we obtain the complex amplitude Hamiltonian $HA_t^{(k)}$ and the real probability Hamiltonian $HP_t^{(k)}=\left |HA_t^{(k)}\right |^2$ for the state $|t\rangle$.

Consider the following Hamiltonians:
\begin{itemize}
\item Desired intensity:
      $H_{\text{desired}}^{(k)} = HP_{t_a}^{(k)} + HP_{t_b}^{(k)}$,
      where $t_a=(1,0,1,0,2)$ and $t_b=(0,1,0,1,2)$ are the two target configurations;
\item Leakage:
      $H_{\text{leak}}^{(k)} = \sum_{\substack{t: t_5=2\\ t \notin \{t_a,t_b\}}} HP_t^{(k)}$,
      which suppresses all other configurations;
\item Balance:
      $H_{\text{balance}}^{(k)} = \left|HA_{t_a}^{(k)} - HA_{t_b}^{(k)}\right |^2$,
      which enforces equality of the amplitudes of the two target components.
\end{itemize}
Then $F=\left (H_{\text{desired}}^{(k)}-0.5H_{\text{balance}}^{(k)}\right )\big /
\left (H_{\text{desired}}^{(k)}+H_{\text{leak}}^{(k)}\right )$ 
and the surrogate objective Hamiltonian for generating candidates is given by
{\small
\begin{equation}\label{eq:Htarget}
H_{\text{target}}^{(k)} = -\,H_{\text{desired}}^{(k)} \;+\; \mu\,\left(H_{\text{leak}}^{(k)} + H_{\text{balance}}^{(k)}\right),
\end{equation}
}where $\mu>0$ is a penalty coefficient balancing the reward for desired events
against the suppression of unwanted amplitudes.
Increasing $\mu$ strengthens the suppression of leakage and
imbalance between the target complex amplitudes.
Minimizing $H_{\text{target}}^{(k)}$ at a fixed $\mu$ is not equivalent to maximizing $F$.
This Hamiltonian is used to generate candidates, whereas candidate selection and acceptance of the current solution are based on $F$.

The full problem Hamiltonian combines the objective part and the unitarity condition:
{\small
\begin{equation}\label{eq:Hproblem_new}
H_{\text{problem}}^{(k)} = H_{\text{target}}^{(k)} + \lambda\,H_{\text{unitary}}^{(k)},
\end{equation}
}
where $\lambda>0$ is the penalty coefficient for deviation from unitarity.

At each iteration, the variable values are updated and $H_{\text{problem}}^{(k)}$ is reconstructed. 
NSGIA is used to sample low-energy spin vectors; the solution with the highest $F$ among these samples is selected and is accepted only if it improves the current value of $F$.

\paragraph{Results}
\label{subsec43}
The following parameter values were used for the iterative algorithm:
$q=0.7$, $\epsilon=10^{-14}$, $r_{\rm min}=10^{-8}$, and $K_{\rm max}=25$.
To minimize the Hamiltonians $H_{\rm problem}^{(k)}$, we used our implementation of NSGIA with the following parameters: number of iterations $T=1500$, time-step parameter $\Delta_0=3$, noise level $\sigma=3$, and momentum smoothing factor $\alpha=0.5$.
Optimization was performed in series of iterations. 
The initial unitary matrix $U^0$, which defines the center of the variable value sets, was generated randomly.

At each iteration of the continuous-solution search algorithm, NSGIA was run $25$ times. 
After each NSGIA run, a set of spin configurations with low energy under $H_{\rm problem}^{(k)}$ was formed. 
The median energy over the NSGIA iterations was used as the energy threshold.
Among the matrices obtained in an NSGIA run that corresponded to this set of low-energy spin configurations, the matrix with the highest fidelity $F$ of the generated state was selected.
If this matrix improved the current Bell-state fidelity, it replaced the current solution.
At the next iteration of the continuous-solution search algorithm, the search region was recentered at the current solution and the variable scales were reduced. 
If $F$ had not reached the prescribed threshold of 0.9999 after a series of iterations, a new series was started with its initial $U^0$ set to the approximate solution obtained in the preceding series.
The penalty coefficients and initial variable scales were set as follows. For the first series of runs, $\mu=0.2$, $\lambda=10$, and
$r_i^{(0)}=0.2$. For subsequent series, $\mu=0.2$, $\lambda=1000$, and $r_i^{(0)}=0.02$.
The first series uses a larger variable scale and a smaller penalty for deviation from unitarity than the subsequent series. 
The penalty coefficient $\mu=0.2$ was chosen heuristically; the final solution is accepted according to $F$.
The parameters of the constructed Hamiltonians are shown in Table~\ref{tab:HFO}.
\begin{table}[H]
\footnotesize
\centering
\caption{Hamiltonian parameters}
\label{tab:HFO}
\renewcommand{\arraystretch}{1.5}
\begin{tabular}{|c|c|c|c|}
\toprule
$H$ & $N_{\rm terms}$ & $nnz(A)$ & $Deg$ \\
\midrule
$H_{\rm desired}^{(0)}$ & $78321$& $418296$ & $8$ \\ \hline 
$H_{\rm leak}^{(0)}$ & $164689$& $898232$ & $8$\\ \hline
$H_{\rm balance}^{(0)}$  & $240561$& $1333368$ & $8$ \\  \hline
$H_{\rm unitary}^{(0)}$ & $5276$& $15300$ & $4$\\ \hline
$H_{\rm leak}^{(0)}+H_{\rm balance}^{(0)}$  & $379249$& $2115320$ & $8$\\
\bottomrule
\end{tabular}
\par\medskip
{\footnotesize Notation: $N_{\rm terms}$~-- number of monomials; $nnz(A)$~-- number of nonzero entries in the incidence matrix; $Deg$~-- degree.}
\end{table}
A total of 2 series of 25 iterations were required. The mean time per iteration was $104$ seconds. 
Computer specifications: AMD Ryzen 7 7700 processor, 8 cores, 3.8 GHz; 64 GB of RAM. The results of the iteration series are presented in Table~\ref{tab:RFO}.
\begin{table}[H]
\footnotesize
\centering
\caption{Results of the iteration series}
\label{tab:RFO}
\begin{adjustbox}{max width=\columnwidth}
\begin{tabular}{|c|c|c|c|c|c|c|}
\toprule
\# &$ F $ & $P$ & $ \bigl\|UU^\dagger - I\bigr\|_F^2$ & $ Desired $& $ Balance $& $Leak$\\
\midrule
 1 & $0.983346$& $ 0.127281$ & $5.1129e-04$ &$0.125795$ &$1.2662e-03$ &$1.4866e-03$ \\  
 2 & $0.999955$& $0.111114$ & $2.6617e-08$& $0.111110$ & $2.2748e-06$&$3.9067e-06$ \\ 
\bottomrule
\end{tabular}
\end{adjustbox}
\end{table}

After all iteration series were completed, the following matrix was obtained for
$U$:
\begin{widetext}
\begin{align}
\operatorname{Re}(U) &=
\begin{pmatrix}
-0.50706452 &  0.24561798 & -0.04619199 &  0.58250398 & -0.19435433 \\
 0.11924462 &  0.39075029 & -0.07192289 & -0.10551027 &  0.35468363 \\
 0.07717419 & -0.09907681 &  0.53339621 &  0.46669161 &  0.08077792 \\
-0.11983008 & -0.67202997 & -0.16450781 &  0.15443173 & -0.05836435 \\
 0.14151626 & -0.33293632 &  0.11563997 & -0.31990186 & -0.50177114
\end{pmatrix},
\\[1ex]
\operatorname{Im}(U) &=
\begin{pmatrix}
 0.06166108 &  0.07621521 & -0.52292318 & -0.00989654 &  0.14214530 \\
 0.51178315 &  0.09879179 & -0.21380665 &  0.47533035 & -0.38429733 \\
 0.47822999 &  0.01658627 &  0.44027545 &  0.04724008 &  0.22442035 \\
 0.21465177 &  0.37660266 & -0.05117625 & -0.12065331 & -0.52406167 \\
 0.38454743 & -0.23890955 & -0.39009759 &  0.25060409 &  0.28609710
\end{pmatrix}.
\end{align}
\end{widetext}
For the resulting approximately unitary matrix, the postselection success probability is $P \approx 0.111114$. 
To obtain a physically realizable scheme, we consider its unitary polar factor.
We use as a reference the value $1/9$ obtained in the recently proposed static five-mode scheme with one measured mode and two ancillary photons~\cite{Fldzhyan2021}.

Let $U = W \Sigma V^{\dagger}$ be the singular value decomposition of the resulting matrix (see Ref.~\cite{Demmel1990}).
Its unitary polar factor $U_{\text{pol}} = W V^{\dagger}$ is the unitary matrix nearest to $U$
in the Frobenius norm (see \cite{Higham1986}).
The target metrics evaluated at the unitary matrix nearest to $U$
are $F\approx 0.999955$ and $P \approx 0.111067$.

\section{Conclusion}\label{sec5}

This work proposes Ising Hamiltonian calculus, a closed, application-oriented formalism for representing and solving mixed-variable optimization problems. 
It is based on: (i) the discrete Walsh--Hadamard transform, which establishes a one-to-one correspondence between the values of a variable and the coefficients of its spin Hamiltonian; 
(ii) a computationally convenient storage format for Hamiltonians and a complete set of algebraic operations on them (including complex multiplication and variable substitution); 
(iii) a heuristic iterative procedure that contracts and translates the search region to approximate the values of continuous problem variables; 
(iv) the NSGIA, a heuristic algorithm based on a normalized sign gradient and stochastic dynamics with projection onto the hypercube.

The applicability of the method is demonstrated on two classes of problems. 
The first is related to tests on graphs from the Gset collection (Max-Cut), and it shows that NSGIA attains the best known value for 20 out of 21 graphs in 250 runs, and for G14 in 1000 runs. 
The second has direct applications in quantum physics: it is the synthesis of a $5\times5$ unitary matrix for Bell-state generation in a linear-optical scheme, 
where the fidelity of $F\approx 0.999955$ is achieved after projection onto the nearest unitary matrix at a success probability of $P\approx 0.111067$, close to $1/9$, that are obtained in the static five-mode scheme with a single measured mode~\cite{Fldzhyan2021}.

It should be noted that NSGIA is heuristic and does not guarantee a global minimum; 
moreover, solving constrained problems requires selecting penalty coefficients and an initial approximation. 
A promising direction for developing the approach embodied in NSGIA is to consider a family of constraints $\sum_{i=1}^nx_i^{2k}-n=0$.
Further research may focus on applying the developed tools to MIMO detection, decoding, and inverse problems in quantum optics, 
as well as on developing adaptive strategies for scale control and automatic parameter selection for the iterative search-region contraction procedure.

\appendix
\section{Proofs of the Propositions in Section~\ref{sec2}}
\label{app:proofs}
\subsection*{Proof of Proposition~\ref{sec2:prop1}}
\begin{proof}

We first prove property 1. By the definition of the indicator polynomial,
{\small
\begin{equation}
\begin{split}
P_k(s)
  &= \frac{1}{M}\prod_{p=1}^{m}
     \bigl(1+(-1)^{k_p}s_p\bigr) \\
  &= \frac{1}{M}\sum_{A\subseteq\{1,\ldots,m\}}
     \left(\prod_{p\in A}(-1)^{k_p}\right)
     \left(\prod_{p\in A}s_p\right),
\end{split}
\end{equation}
}
where the sum runs over all subsets $A$ of $\{1,\ldots,m\}$.
The monomial $S_j(s)$ corresponds to the subset $A_j = \{p: j_p = 1\}$.
The coefficient of $S_j(s)$ in the expansion of $P_k(s)$ is therefore
{\small
\begin{equation}
\begin{split}
h_{kj}^{m}
  &= c_j(P_k)
   = \frac{1}{M}\prod_{p \in A_j} (-1)^{k_p} \\
  &= \frac{1}{M}\prod_{p=1}^{m} (-1)^{k_p j_p}
   = \frac{(-1)^{\sum_{p=1}^{m} k_p j_p}}{M}.
\end{split}
\end{equation}
}
Property 2 follows from property 1 and the definition of the Kronecker product:
{\small
\begin{equation}
(\mathsf{H}^{\otimes m})_{kj} = \prod_{p=1}^m \mathsf{H}_{1+k_p, 1+j_p} = (-1)^{\sum_{p=1}^m k_p j_p} = M\mathsf{h}_{kj}^m.
\end{equation}
}
Property 3 follows from the properties of the Kronecker product:
{\small
\begin{equation}
\begin{split}
\mathsf{H}_m^2 &= \frac{1}{M^2}(\mathsf{H}^{\otimes m})^2 = \frac{1}{M^2}(\mathsf{H}^2)^{\otimes m} \\
    &= \frac{1}{M^2}(2E_2)^{\otimes m} = \frac{1}{M} E_M.
\end{split}
\end{equation}
}
\end{proof}

\subsection*{Proof of Proposition~\ref{sec2:prop2}}
\begin{proof}
By the definition of $\mathsf{H}_m$, we have $P_k(s) = \sum_{j=1}^M \mathsf{h}_{kj}^m S_j(s)$.
Thus, for $f(s) = \sum_k x_k(f) P_k(s)$,
{\small
\begin{equation}
\begin{split}
f(s) &= \sum_{k=1}^M x_k(f) \sum_{j=1}^M \mathsf{h}_{kj}^m S_j(s) \\
    &= \sum_{j=1}^M \left( \sum_{k=1}^M x_k(f) \mathsf{h}_{kj}^m \right) S_j(s).
\end{split}
\end{equation}
}
Consequently, $c_j(f) = \sum_{k=1}^M x_k(f) \mathsf{h}_{kj}^m$, which in matrix form gives
$c(f) = x(f) \mathsf{H}_m$.
Multiplying this equality on the right by $\mathsf{H}_m^{-1}$, which equals $M \mathsf{H}_m$ by property 3 of Proposition~\ref{sec2:prop1},
yields the inverse transform.
\end{proof}

\subsection*{Proof of Proposition~\ref{sec2:prop3}}
\begin{proof}

We first find the Hamiltonian for the value vector $x'=(0,1,\dots,M-1)$.
Let $c'_j$ denote the expansion coefficients in $H_{x'}(s)=\sum_{j}c'_jS_j(s)$. By Proposition~\ref{sec2:prop2},
{\small
\begin{equation}
c'_j = \frac{1}{M}\sum_{k=1}^{M}(k-1)(-1)^{\sum_{p=1}^{m}k_p j_p},
\end{equation}
}
where $k_p,j_p\in\{0,1\}$ are the bits of $k-1$ and $j-1$, with $p=1$ corresponding to the most significant bit and $p=m$ to the least significant bit.
Writing $k-1 = \sum_{t=1}^{m} 2^{m-t} k_t$ and substituting into the expression gives
{\small
\begin{equation}
c'_j = \frac{1}{M} \sum_{t=1}^{m} 2^{m-t} \underbrace{\sum_{k_1,\dots,k_m=0}^{1} k_t \prod_{p=1}^{m} (-1)^{k_p j_p}}_{S_t}.
\end{equation}
}
The inner sum of products, each of whose factors depends on a single index, can be written as a product of sums over the individual indices:
{\small
\begin{equation}
\begin{split}
S_t &= \Bigl(\sum_{k_t=0}^{1} k_t (-1)^{k_t j_t}\Bigr)
       \prod_{\substack{p=1\\ p\neq t}}^{m} \Bigl(\sum_{k_p=0}^{1} (-1)^{k_p j_p}\Bigr) \\
    &= (-1)^{j_t}\prod_{\substack{p=1\\ p\neq t}}^{m} \Bigl(1+(-1)^{j_p}\Bigr).
\end{split}
\end{equation}
}
Hence, $S_t\neq 0$ only if $j_p=0$ for all $p\neq t$. This means that
for a nonzero coefficient $c'_j$, the number $j-1$ contains at most one 1 in its binary representation. There are two possible cases.
\begin{enumerate}
\item All $j_p=0$ ($j=1$). Then all $S_t = 2^{m-1}$ make a nonzero contribution,
so
{\small
\begin{equation}
c'_1 = \frac{1}{M}\sum_{t=1}^{m} 2^{m-t} \cdot 2^{m-1}
= \frac{2^{m-1}}{M}(2^{m}-1) = \frac{M-1}{2}.
\end{equation}
}
\item There exists $j_p=1$, with $j_q=0$ for $q\neq p$. Then $j = 1+2^{m-p}$. In this case, $S_t\neq 0$ only when $t=p$, and $S_p=-2^{m-1}$. Thus,
{\small
\begin{equation}
\begin{split}
c'_{1+2^{m-p}} &= \frac{1}{M} \cdot 2^{m-p} \cdot (-2^{m-1}) \\
    &= -\frac{2^{2m-p-1}}{2^m} = -2^{m-p-1}.
\end{split}
\end{equation}
}
\end{enumerate}
We have shown that
$H_{x'}(s)=\frac{M-1}{2}-\sum_{p=1}^m2^{m-p-1}s_p$.
Applying a linear transformation to the value vector gives
$H_{x}(s) = a + \frac{b-a}{M-1} H_{x'}(s)$.
Then
$c_1 = a + \frac{b-a}{M-1}\cdot c'_1 = \frac{a+b}{2}$,
and for the indices $j = 1+2^{m-p}$, $p=1,\dots,m$, we have
\begin{equation}
c_j = \frac{b-a}{M-1} c'_j = -\frac{b-a}{M-1}\,2^{m-p-1}.
\end{equation}
This completes the proof.
\end{proof}

\section{Pseudocode for the Algorithms in Section~\ref{sec3}}
\label{app:algorithms}
\setcounter{algorithm}{0}
\renewcommand{\thealgorithm}{\arabic{algorithm}}

\subsection*{Pseudocode for Algorithm~\ref{alg:energy}}

\begin{algorithm}[H]
\caption{Compute energy of spin configurations}
\label{alg:energy}
\begin{algorithmic}[1]

\footnotesize
\Require $\mathbf{S} \in \{-1, 1\}^{n \times K}$ \, (each column is a spin configuration);
\Statex \quad $\mathbf{H}.A$ \, -- sparse Boolean incidence matrix of size $T \times n$;
\Statex \quad $\mathbf{H}.c$ \, -- coefficient vector of size $T\times 1$.
\Ensure Energy vector $\mathbf{E} \in \mathbb{R}^{1 \times K}$ for all configurations.
\State Convert spins to binary variables:
\Statex \qquad $\mathbf{B} \gets \frac{1}{2}(\mathbf{1} - \mathbf{S})$ \Comment{$\mathbf{B} \in \{0, 1\}^{n \times K}$}
\State Compute term sums (integer matrix multiplication):
\Statex \qquad $\mathbf{Sums} \gets \mathbf{H}.A \cdot \mathbf{B}$ \Comment{size $T \times K$}
\State Transform sums into spin products ($\pm 1$):
\Statex \qquad $\mathbf{P} \gets \mathbf{1} - 2 \cdot \left (\mathbf{Sums} \bmod 2\right )$ \Comment{$\mathbf{P} \in \{-1, 1\}^{T \times K}$}
\State Evaluate total energy for each configuration:
\Statex \qquad $\mathbf{E} \gets \mathbf{H}.c^{\mathsf{T}} \cdot \mathbf{P}$
\State \Return $\mathbf{E}$

\end{algorithmic}
\end{algorithm}

\subsection*{Pseudocode for Algorithm~\ref{alg:energy_real}}

\begin{algorithm}[H]

\caption{Compute energy for real-valued configurations}
\label{alg:energy_real}
\begin{algorithmic}[1]
\footnotesize
\Require $\mathbf{X} \in \mathbb{R}^{n \times K}$ (each column is a point);
\Statex \quad $\mathbf{H}.A$ -- sparse Boolean incidence matrix of size $T \times n$;
\Statex \quad $\mathbf{H}.c$ -- coefficient vector of length $T$.
\Ensure Energy row vector $\mathbf{E} \in \mathbb{R}^{1 \times K}$ for all $K$ configurations.
\State Save: $ \mathbf{X}_{\mathrm{safe}}\gets \mathbf{X}$
\State Find original zero positions: $\mathbf{Z} \gets (\mathbf{X} == 0)$ \Comment{logical $n \times K$}
\If{$\operatorname{any}(\mathbf{Z})$}
    \State Replace all zeros by $1$: $\mathbf{X}_{\mathrm{safe}}[\mathbf{Z}] \gets 1$
\EndIf
\State Compute signs and absolute values:
\Statex \qquad $\mathbf{S} \gets \operatorname{sign}(\mathbf{X}_{\mathrm{safe}})$, \quad $\mathbf{A} \gets |\mathbf{X}_{\mathrm{safe}}|$ \Comment{element-wise}
\State Take the logarithm of absolute values:
\Statex \qquad $\mathbf{L} \gets \log(\mathbf{A})$ \Comment{element-wise}
\State Compute products of absolute values for every term and sample:
\Statex \qquad $\mathbf{Am} \gets \exp(\mathbf{H}.A \cdot \mathbf{L})$ \Comment{matrix product, $T \times K$}
\State Convert signs to binary variables:
\Statex \qquad $\mathbf{B} \gets \frac{1}{2}(\mathbf{1} - \mathbf{S})$ \Comment{$\mathbf{B} \in \{0, 1\}^{n \times K}$}
\State Compute sign factors ($\pm 1$) for each term:
\Statex \qquad $\mathbf{Sm} \gets \mathbf{1} - 2 \cdot (\mathbf{H}.A \cdot \mathbf{B} \bmod 2)$ \Comment{$\mathbf{Sm} \in \{-1, 1\}^{T \times K}$}
\State Assemble raw monomials (as if zeros were $1$):

\Statex \qquad $\mathbf{M}_{\text{raw}}[t,k] \gets \mathbf{H}.c[t] \;\mathbf{Sm}[t,k]\; \mathbf{Am}[t,k]$ \Comment{element-wise product, $T \times K$}

\If{$\operatorname{any}(\mathbf{Z})$}
    \State Count how many original zeros fall into each term and sample:
    \Statex \qquad $\mathbf{C}_{\text{zero}} \gets \mathbf{H}.A \cdot \mathbf{Z}$ \Comment{integer matrix $T \times K$}
    \State Zero out terms that originally contained at least one true zero:
    \Statex \qquad $\mathbf{M}_{\text{raw}}[\mathbf{C}_{\text{zero}} > 0] \gets 0$
\EndIf
\State Sum contributions over all terms:
\Statex \qquad $\mathbf{E} \gets \sum_{t=1}^{T} (\mathbf{M}_{\text{raw}})_{t,\cdot}$ \Comment{row vector $1 \times K$}
\State \Return $\mathbf{E}$

\end{algorithmic}
\end{algorithm}

\subsection*{Pseudocode for Algorithm~\ref{alg:energy_grad_real}}

\begin{algorithm}[H]

\caption{Compute energy and gradient for a real-valued point}
\label{alg:energy_grad_real}
\begin{algorithmic}[1]
\footnotesize
\Require $\mathbf{x} \in \mathbb{R}^{n}$ (single point);
\Statex \quad $\mathbf{H}.A$ -- sparse Boolean incidence matrix of size $T \times n$;
\Statex \quad $\mathbf{H}.c$ -- coefficient vector of length $T$.
\Ensure Energy $E \in \mathbb{R}$ and gradient $\mathbf{g} \in \mathbb{R}^{1 \times n}$.
\State Identify original zeros: $\mathbf{z} \gets (\mathbf{x} == 0)$ \Comment{logical $n \times 1$}
\State \textbf{Replace each zero with $1$}:
\Statex \qquad $\mathbf{x}_{\text{safe}} \gets \mathbf{x}$; \quad $\mathbf{x}_{\text{safe}}[\mathbf{z}] \gets 1$
\State Compute auxiliary vectors:
\Statex \qquad $\mathbf{s} \gets \operatorname{sign}(\mathbf{x}_{\text{safe}})$, \quad $\mathbf{a} \gets |\mathbf{x}_{\text{safe}}|$, \quad $\boldsymbol{\ell} \gets \log(\mathbf{a})$, \quad $\mathbf{invx} \gets \mathbf{1} \oslash \mathbf{x}_{\text{safe}}$
\State Products of absolute values:
\Statex \qquad $\mathbf{am} \gets \exp(\mathbf{H}.A \cdot \boldsymbol{\ell})$ \Comment{$T \times 1$}
\State Binary representation of signs:
\Statex \qquad $\mathbf{b} \gets \frac{1}{2}(\mathbf{1} - \mathbf{s})$ \Comment{$\{0,1\}^n$}
\State Sign factors:
\Statex \qquad $\mathbf{sm} \gets \mathbf{1} - 2 \cdot (\mathbf{H}.A \cdot \mathbf{b} \bmod 2)$ \Comment{$\{-1,1\}^T$}
\State Raw monomials (with $1$ in place of original zeros):
\Statex \qquad $\mathbf{m} \gets \mathbf{H}.c \odot \mathbf{sm} \odot \mathbf{am}$ \Comment{element-wise product, $T \times 1$}
\If{any($\mathbf{z}$)}
    \State Count original zeros per term:
    \Statex \qquad $\mathbf{c}_{\text{zero}} \gets \mathbf{H}.A \cdot \mathbf{z}$ \Comment{integer $T \times 1$}
    \State Energy from terms without zeros:
    \Statex \qquad $E \gets \sum_{t: \mathbf{c}_{\text{zero}}[t] = 0} \mathbf{m}_t$
    \State Gradient from terms with no zero (uses division by $x_j$):
    \Statex \qquad $\mathbf{G}_0 \gets \bigl(\mathbf{H}.A^{\mathsf{T}} \cdot (\mathbf{m} \odot (\mathbf{c}_{\text{zero}} = 0))\bigr) \odot \mathbf{invx}$
    \State Form sparse matrix restricted to zero-variable columns:
    \Statex \qquad $\mathbf{A}_{\text{zero}} \gets \mathbf{H}.A[t,i]\;\mathbf{z}[i]$ \Comment{sparse $T \times n$}
    \State Gradient from terms with exactly one zero (no division):
    \Statex \qquad $\mathbf{G}_1 \gets \mathbf{A}_{\text{zero}}^{\mathsf{T}} \cdot (\mathbf{m} \odot (\mathbf{c}_{\text{zero}} = 1))$
    \State Combine gradient components:
    \Statex \qquad $\mathbf{g} \gets (\mathbf{G}_0 + \mathbf{G}_1)^{\mathsf{T}}$ \Comment{$1 \times n$}
\Else
    \State All terms contribute; standard formula for $x_j \neq 0$:
    \Statex \qquad $E \gets \sum_{t=1}^{T} \mathbf{m}_t$
    \Statex \qquad $\mathbf{g} \gets (\mathbf{m}^{\mathsf{T}} \cdot \mathbf{H}.A) \odot \mathbf{invx}^{\mathsf{T}}$ \Comment{$1 \times n$}
\EndIf
\State \Return $\mathbf{g}$, $E$

\end{algorithmic}
\end{algorithm}

\subsection*{Pseudocode for Algorithm~\ref{alg:quantum_solver}}

\begin{algorithm}[H]
\caption{Quantum-inspired solver for higher-order unconstrained minimization}
\label{alg:quantum_solver}
\begin{algorithmic}[1]
\footnotesize
\Require Hamiltonian \(H(s)\), parameters: \(T\) (number of iterations), \(\Delta_0\) (time-step parameter), \(\sigma\) (noise level), \(\alpha\) (smoothing factor).
\Ensure \(s^{\mathrm{best}}\), \(E^{\mathrm{best}}\), results of all iterations \(s(t), H(s(t))\).
\State Define \(\sign_{\pm} (x)=\sign (x),  x\ne 0\)  and \(\sign_{\pm}(0)=1\).
\State Initialize amplitudes \(x \sim \mathcal{N}(0,1)^n\), \(s \leftarrow \sign_{\pm} (x)\), \(x\gets 10^{-4} s\);
\State  \(s^{\mathrm{best}} \leftarrow s\), \(E^{\mathrm{best}} \leftarrow H(s)\),  \(\Delta x_i^{\mathrm{avg}}\leftarrow 0\).
\State \(\Delta_0 \leftarrow \Delta_0\sqrt{n}\),  \(\sigma \leftarrow \sigma\sqrt{n}\)
\For{\(t=0\) to \(T-1\)}
    \State Generate random \(\xi \sim \mathcal{N}(0,1)^n\).
    \State Orthogonalize \(\xi \leftarrow \xi-(x^T\xi)x/(x^Tx)\).
    \If {\(\|\xi\| = 0\)}
    \State \(\xi \leftarrow 0\)
    \Else 
    \State \( \xi \leftarrow \sigma \xi/\|\xi\|\) \Comment{normalized noise}
    \EndIf   
    \State Using Algorithm~\ref{alg:energy_grad_real} compute gradient \(g = \nabla H(x)\).
    \State \(\Delta(t) \leftarrow \Delta_0(1-t/T)\).
    \State Generate random numbers \(r_1,r_2 \sim \mathcal{U}(0,1)\).
    \If {\(\|\sign(g)\| = 0\)}
    \State \(d_g \leftarrow 0\)
    \Else 
    \State \( d_g \leftarrow  \sign(g)/\|\sign(g)\|\)
    \EndIf
    
    \State \(v\leftarrow -r_1 x + r_2 \xi\)
    \If {\(\|v\| = 0\)}
    \State \(d_r \leftarrow 0\)
    \Else 
    \State \( d_r \leftarrow v/\|v\|\)
    \EndIf
     
    \State \(\Delta x \leftarrow \left( d_r - d_g \right ) \Delta(t)\).
    \State \(\Delta x^{\mathrm{avg}} \leftarrow \alpha \Delta x^{\mathrm{avg}} + (1-\alpha) \Delta x\).
    \State \(x \leftarrow \min(\max(x + \Delta x^{\mathrm{avg}}, -1), 1)\).
    \State \(s \leftarrow \sign_{\pm}(x)\).
    \State Using Algorithm~\ref{alg:energy} compute energy \(H(s)\).
    \State \(s\_hist[t]\gets s\), \quad \(E\_hist[t]\gets H(s)\). 
     \If{\(H(s) < E^{\mathrm{best}}\)}
        \State \(E^{\mathrm{best}} \leftarrow H(s),\quad s^{\mathrm{best}} \leftarrow s\).
    \EndIf

\EndFor
\State \Return  \(s^{\mathrm{best}}, E^{\mathrm{best}},s\_hist[0:T-1], E\_hist[0:T-1]\).

\end{algorithmic}
\end{algorithm}

\bibliographystyle{unsrturl}
\bibliography{references}

\end{document}